\newif\ifsubmissionlayout
\submissionlayoutfalse 
\ifsubmissionlayout
  \documentclass[sts]{imsart}
\else
  \documentclass[sts,preprint]{imsart}
\fi

\RequirePackage{amsthm,amsmath,amsfonts,amssymb}
\RequirePackage[authoryear]{natbib}
\RequirePackage[colorlinks,citecolor=blue,urlcolor=blue]{hyperref}
\RequirePackage{graphicx}
\RequirePackage{booktabs,array,tabularx}

\startlocaldefs
\theoremstyle{plain}
\newtheorem{lemma}{Lemma}
\newtheorem{corollary}{Corollary}
\newtheorem{proposition}{Proposition}
\theoremstyle{definition}
\newtheorem{example}{Example}

\newcommand{\tr}{\operatorname{tr}}

\newcommand{\rank}{\operatorname{rank}}
\newcommand{\nnz}{\operatorname{nnz}}
\newcommand{\one}{\mathbf{1}}
\newcommand{\E}{\mathbb{E}}
\newcommand{\R}{\mathbb{R}}
\newcommand{\norm}[1]{\left\lVert#1\right\rVert}
\newcommand{\opn}[1]{\norm{#1}_{\mathrm{op}}}
\newcommand{\maxn}[1]{\norm{#1}_{\max}}
\newcommand{\bpT}{b_{p,T}}
\newcommand{\wpT}{\omega_{p,T}}
\newcommand{\trS}{\varsigma}

\makeatletter
\def\common@pub@types@hook{\def\betal{et al.}}
\makeatother
\newcolumntype{Y}{>{\raggedright\arraybackslash}X}
\newcolumntype{P}[1]{>{\raggedright\arraybackslash}p{#1}}
\endlocaldefs

\begin{document}

\begin{frontmatter}
\pdfsubject{Quantum algorithms for high-dimensional covariance matrix estimation using a factor-model benchmark}
\title{Quantum Algorithms for High-Dimensional Covariance Matrix Estimation: Statistical Accuracy and Computational Cost}
\runtitle{Quantum Algorithms for Covariance Estimation}
\runauthor{A. Habibnia and H. Kazemzadeh}

\begin{aug}
\author[A]{\fnms{Ali}~\snm{Habibnia}\ead[label=e1]{habibnia@vt.edu}}
\author[B]{\fnms{Houman}~\snm{Kazemzadeh}\ead[label=e2]{houman@xylemed.com}}
\address[A]{Ali Habibnia is Assistant Professor, Department of Economics, Virginia Tech, Blacksburg, Virginia, USA\printead[presep={\ }]{e1}.}
\address[B]{Houman Kazemzadeh is Chief AI Officer, Xylemed, Dubai, United Arab Emirates\printead[presep={\ }]{e2}.}
\end{aug}

\begin{abstract}
We review quantum algorithms for estimating high-dimensional covariance matrices from classical observations. Using principal orthogonal complement thresholding (POET) as a benchmark, we compare quantum and classical costs at numerical tolerances derived from statistical error rates. We derive entrywise error bounds for two ways of using an approximate factor subspace. When the leading eigenvalues dominate, our bound for least-squares regression on the estimated scores allows larger subspace errors than our bound for direct reconstruction. In 100 simulated panels, we rotated the leading subspace towards three variables. Under the default hard threshold, subtracting the directly fitted common covariance yielded six positive-definite estimates. Projecting out the factors or refitting the loadings by least squares yielded 100 each. With few factors, forming all residual covariances can cost more than extracting the factors. Published bounds leave open whether quantum computation reduces the total cost.
\end{abstract}

\begin{keyword}
\kwd{Covariance estimation}
\kwd{approximate factor models}
\kwd{POET}
\kwd{quantum algorithms}
\kwd{quantum principal component analysis}
\kwd{portfolio risk}
\end{keyword}

\end{frontmatter}

\section{Introduction}\label{sec:intro}

A covariance matrix can be computed accurately and estimated poorly. When the number of variables is comparable to the number of observations, sample eigenvalues can be poor estimates of their population counterparts. A portfolio chosen to minimise variance on that same sample can also appear less risky than it is. Shrinkage modifies the spectrum, factor models represent common variation through a small number of components, and sparsity limits residual dependence. Each choice affects which features of the covariance matrix must be estimated accurately.

Quantum algorithms can extract spectral information and transform singular values \citep{lloyd,qsvt}. Given suitable access to a well-conditioned linear system, they can prepare a state proportional to its solution \citep{hhl}. Recovering the coordinates requires further measurements. For a fixed estimator and sample, an approximate computation introduces numerical error but leaves sampling error unchanged.

For a fixed portfolio the analyst can compute the sample variance directly from the portfolio returns. Choosing the weights requires enough information to compare portfolios. Estimating factor loadings or a reusable covariance matrix requires still other outputs. We compare costs for a specified output and accuracy on the same observations.

\begin{example}\label{ex:three}
Consider three series whose covariance matrix is one of
\begin{equation}\label{eq:three}
 \Sigma^{(\pm)}=\begin{pmatrix}3&0&0\\0&1&\pm\tfrac12\\0&\pm\tfrac12&1\end{pmatrix}.
\end{equation}
Both matrices have eigenvalues $3$, $3/2$ and $1/2$ and leading eigenvector $(1,0,0)^\top$. Yet the average of the last two series has variance $3/4$ under $\Sigma^{(+)}$ and $1/4$ under $\Sigma^{(-)}$.
\end{example}

For $a=(0,\tfrac12,\tfrac12)^\top$, the variance $a^\top\Sigma a$ depends on the sign of a residual covariance. Neither the leading eigenpair nor the full list of eigenvalues distinguishes the two cases. If this variance is all we need, we can estimate it directly from the observed average.

We study covariance matrices of \emph{classical observations}, meaning that the data are recorded as numerical values. Quantum algorithms already address covariance directly in particular settings. With quantum access to historical returns, \citet{rebentrost} construct a quantum state proportional to the sample covariance. In a Gaussian mixture model, \citet{qem} recover classical estimates of the component covariance updates. These outputs have different statistical uses. Table~\ref{tab:targets} pairs several outputs with classical calculations that supply the same quantities.

Our benchmark is principal orthogonal complement thresholding (POET), which combines a low-rank common component with an entrywise thresholded residual covariance \citep{poet}. The leading eigenspace and the sample covariance within it determine the estimated common component. The residual, however, is thresholded in the coordinates of the observed variables. We therefore examine what quantum principal component analysis (qPCA), classical readout of spectral information, and quantum estimation of moments can each supply to the estimator \citep{lloyd,bellante,chen,kothari}.

\citet{wang2012} introduced quantum computation and simulation to readers of this journal. Other introductions address statisticians \citep{wangsong,wangliu,lopatnikova} and economists \citep{hull}. Reviews in finance cover trading and portfolio algorithms \citep{herman,laura,gomez,hlatshwayo}. In a forecasting application, \citet{li2026reservoir} use a simulated quantum reservoir to predict the monthly realised volatility of the S\&P~500 index. The costs of data access and of a complete quantum computation are discussed by \citet{qram} and \citet{dalzellsurvey}. Our comparison builds on the distinction between computational precision and statistical accuracy explored by \citet{ciliberto2020} for supervised learning.

We derive sufficient numerical tolerances for estimating individual principal directions and for reconstructing their combined contribution to the covariance. The distinction matters when two leading eigenvalues are close. Their eigenvectors may then be hard to distinguish even though their span is well determined. Proposition~\ref{prop:weighted-rates} gives conditions under which replacing the exact sample common covariance by a numerical approximation preserves the rates for estimating the inverse covariance and for relative Frobenius loss. The result requires separate control of the thresholded residual. As in the original POET formulation, rotations within a tied block of retained eigenvectors leave the common covariance unchanged.

An analyst with a numerical basis and the observations can also regress each series on the estimated factor scores. With exact principal components and matching thresholds, this gives the familiar POET fit \citep[Theorem~1]{poet}. With an approximate basis, refitting changes the common covariance and can reduce the accuracy needed from the spectral calculation. We count this additional use of the observations for both classical and quantum routines. With few factors, computing all residual covariances can still cost more than extracting the factors. The available bounds leave open whether a quantum routine reduces the cost of the complete estimate.

In 100 simulated panels we imposed rotations of the leading subspace towards three variables. Holding the fitted common covariance fixed, we obtained six positive-definite estimates by subtraction and 100 by projecting the observations onto the orthogonal complement before thresholding. Both calculations used the default hard threshold. At the same operator error, rotations spread across many variables gave 100 positive-definite estimates under either construction. Refitting the loadings on the scores from the concentrated rotations also gave 100 positive-definite estimates. In a second experiment we computed the subspace iteratively from a random start. The benefit of refitting depended on the number of updates and the strength of the factors.

To assess the role of residual correlations in portfolio choice, we first examine allocation under the population covariance. We require nonnegative weights (a long-only portfolio) and measure how much capital moves between assets when we omit residual correlations. In a design with banded residual correlations, this reallocated a median of $1.42\%$ of capital and raised portfolio variance by a median of $0.08\%$, evaluated under the full covariance. In a design with strongly correlated pairs and unequal residual variances, the corresponding medians were $32.29\%$ and $16.34\%$. We then examine whether estimating those correlations from a finite sample improves the allocation.

Section~\ref{sec:classical} introduces POET and the simulation design. Sections~\ref{sec:access} and~\ref{sec:methods} describe quantum computation and the outputs of published algorithms. We derive numerical tolerances in Section~\ref{sec:budget}, compare costs and examine sensitivity to numerical errors in Section~\ref{sec:evidence}, and study portfolio risk in Section~\ref{sec:portfolio}. Section~\ref{sec:agenda} concludes. The supplement gives proofs, calculations and empirical details \citep{habibniakazemzadeh2026supplement}.

\begin{table*}[t]
\caption{Different quantities requested from the same panel of observations. A pilot is an initial estimate used to construct the regularised covariance.}\label{tab:targets}
\small
\begin{tabularx}{\textwidth}{@{}P{2.9cm}YY@{}}
\toprule
Requested output & Statistical use & Classical comparison \\
\midrule
Fixed portfolio variance & One variance at a tolerance informed by its sampling variability. & Form the centred portfolio returns and sum their squares, using the same divisor as the sample covariance. \\
Individual principal directions & Each eigenvector is determined up to an overall sign if its eigenvalue is simple. The relative signs of its coordinates matter for covariance estimation. & Use block iteration on the sample covariance, or diagonalise the $T\times T$ matrix of inner products between observations and recover the variable-space directions. \\
Common covariance & A basis of the leading subspace and the covariance within it determine the common component. Changing the basis within the subspace leaves the reconstructed matrix unchanged. & Estimate the basis, compute the covariance within it, and check the reconstructed entries. \\
Regularised covariance & Reusable estimates of the common and residual covariances, assessed by a loss for the matrix or for a subsequent decision. & Compute classical POET, including the residual entries and their thresholds. \\
\bottomrule
\end{tabularx}
\end{table*}

\section{Statistical targets and classical covariance structure}\label{sec:classical}

\subsection{Population, empirical and computational targets}

Let $r_t\in\R^p$ have mean $\mu$ and covariance
\begin{equation}
 \Sigma=\E[(r_t-\mu)(r_t-\mu)^\top].
\end{equation}
For a sample of size $T$, let $X$ be the $T\times p$ panel with demeaned observations as rows and set $n=T-1$. The empirical covariance is
\begin{equation}\label{eq:sample}
 S=\frac{X^\top X}{n}=V\widehat\Lambda_{\rm all}V^\top,
 \quad \widehat\lambda_1\geq\cdots\geq\widehat\lambda_p\geq0.
\end{equation}
Here $V=(v_1,\ldots,v_p)$ is orthogonal and $\widehat\Lambda_{\rm all}$ is the diagonal matrix of sample eigenvalues in decreasing order. Since $\rank(S)\leq\min(p,T-1)$, the matrix $S$ is singular when $p\geq T$. Even when $p<T$, inverting $S$ can amplify the errors in its small eigenvalues. The aspect ratio $p/n$ is a useful diagnostic under independent sampling, but it does not measure the effective information in a panel with arbitrary serial dependence. A conditional covariance that changes over time also requires a specification of the conditioning information and the estimation window.

Sampling and model error concern an estimator $\widehat\Sigma$ relative to $\Sigma$. Algorithmic error concerns an approximation $\widetilde\Sigma$ relative to $\widehat\Sigma$. Measurement and readout error concern the quantities actually returned by the implementation. When the implementation returns an explicit matrix $\widetilde\Sigma$, the second term below includes any measurement error. In any fixed matrix norm,
\begin{equation}\label{eq:error}
 \norm{\widetilde\Sigma-\Sigma}
 \leq \norm{\widehat\Sigma-\Sigma}
       +\norm{\widetilde\Sigma-\widehat\Sigma}.
\end{equation}
When the output is a quantum state or an oracle, one must relate the error in that representation to the statistical quantity of interest, such as $w^\top\widehat\Sigma w$ for a fixed vector $w$. Repeated independent measurements on states prepared from the same sample can reduce measurement variability. Any fixed preparation bias and the sampling error of the original observations remain.

For a symmetric error matrix $E$, the operator norm $\opn E=\max_{\norm x_2=1}|x^\top Ex|$ measures the largest absolute variance error over unit directions. The maximum-entry norm $\maxn E=\max_{i,j}|E_{ij}|$ measures the worst coordinate error. The squared Frobenius norm $\norm E_F^2=\sum_{i,j}E_{ij}^2$ aggregates errors across all entries, so $\norm E_F^2/p^2$ is their mean square. Precision estimation targets $\Sigma^{-1}$. A particular application may require only $\Sigma^{-1}h$ for a given vector $h$, or the scalar $w^\top\Sigma w$.

\subsection{Shrinkage and regularised precision}

Linear shrinkage towards a scaled identity takes the form
\begin{equation}\label{eq:shrink}
 \widehat\Sigma_\alpha=(1-\alpha)S+\alpha\bar\lambda I,
 \quad \bar\lambda=\tr(S)/p,\quad 0\leq\alpha\leq1.
\end{equation}
\citet{lw04} choose the linear shrinkage intensity to minimise a quadratic loss for the covariance matrix. Nonlinear shrinkage allows different corrections across empirical eigenvalues \citep{lw12,lw20}. \citet{ledoitwolf22} review both. Such estimators are direct benchmarks for quantum spectral procedures, and they show that the statistical rule for modifying eigenvalues should be distinguished from the algorithm used to apply it. The same distinction applies to spiked-model shrinkage \citep{dgj}.

Linear shrinkage also shows how numerical error propagates. If the weight $\alpha$ and the target $\bar\lambda I$ in~\eqref{eq:shrink} are fixed, replacing $S$ by $\widetilde S$ changes the shrunken estimate by $(1-\alpha)(\widetilde S-S)$, so a numerical error bound in any matrix norm carries over with the factor $1-\alpha$. An estimated target trace or shrinkage intensity adds a further error term. A spectral filter can suffice for the action of the inverse on a vector or for a quadratic form. Returning an explicit dense $p\times p$ covariance matrix requires writing order $p^2$ numbers, even if its entries can be reconstructed classically from a compact representation. For a factor estimator, the thresholded residual introduces a further source of error.

Sparsity of a covariance and sparsity of its inverse are different assumptions. Entrywise covariance thresholding regularises marginal associations \citep{bickellevina,cai}. The graphical lasso instead estimates a sparse precision matrix through a penalised likelihood \citep{glasso}. A quantum implementation of an $\ell_1$-regularised regression or optimisation primitive therefore cannot be called a covariance estimator until the statistical construction in which it is used has been specified.

\subsection{Approximate factor models and POET}

An approximate factor model writes
\begin{equation}\label{eq:factor}
 r_t-\mu=Bf_t+u_t,\quad
 \Sigma=B\Sigma_f B^\top+\Sigma_u,
\end{equation}
where $B$ is a $p\times k$ loading matrix, $f_t\in\R^k$ is the factor vector and $u_t\in\R^p$ is the idiosyncratic component. The two vectors are uncorrelated, with covariances $\Sigma_f$ and $\Sigma_u$, respectively. Typically $k\ll p$. The common covariance $C_f=B\Sigma_f B^\top$ has rank at most $k$. For pervasive factors its $k$ leading eigenvalues are of order $p$. With suitable restrictions on residual dependence, principal component analysis (PCA) can then separate common from idiosyncratic variation even when some residual covariances are nonzero.

For any invertible $k\times k$ matrix $H$, the loadings $BH^{-1}$ and factors $Hf_t$ generate the same observations, and this ambiguity leaves $C_f$ unchanged. If $U$ is an orthonormal basis of the loading space, $A=U^\top C_fU$ is the common covariance expressed in this basis. For any orthogonal change of basis $O$,
\[
 C_f=UAU^\top=(UO)(O^\top AO)(UO)^\top.
\]
The projector $UU^\top$ identifies the space, but reconstructing the common covariance also requires the covariance $A$ in that space.

Let $V_k=(v_1,\ldots,v_k)$ and $\widehat\Lambda_k=\operatorname{Diag}(\widehat\lambda_1,\ldots,\widehat\lambda_k)$. POET forms the sample common covariance $C_k$, subtracts it from $S$ and thresholds the residual $R$ before adding $C_k$ back \citep{poet}. Thus
\begin{equation}\label{eq:poet}
\begin{aligned}
 C_k&=\sum_{j=1}^k\widehat\lambda_jv_jv_j^\top,
 \quad R=S-C_k,\\
 \widehat\Sigma_{\mathrm{POET}}&=C_k+\mathcal T_\tau(R).
\end{aligned}
\end{equation}
Thresholding exploits \emph{conditional sparsity}. Once we account for the factors, only a limited number of covariances in each row of $\Sigma_u$ can be large. We use the scales
\[
  \bpT=\sqrt{\log(p)/T},\qquad
  \wpT=\bpT+p^{-1/2}.
\]
The first reflects sampling error across all entries. The second also allows for the difference between the population principal components and the latent factor component (Section~2.4). Our default rule hard-thresholds residual correlations at $\tau=c_\tau\wpT$ with $c_\tau=1$. In covariance units this gives $t_{ij}=\tau\sqrt{R_{ii}R_{jj}}$ for $i\ne j$, and
\[
 [\mathcal T_\tau(R)]_{ij}=
 \begin{cases}
 R_{ii}, & i=j,\\
 R_{ij}\,\mathbf 1\{|R_{ij}|\geq t_{ij}\}, & i\ne j.
 \end{cases}
\]
In numerical work we use $s_i=\sqrt{\max\{R_{ii},10^{-12}\}}$ and $t_{ij}=\tau s_i s_j$. This floor affects only the thresholds. We retain the raw diagonal. Throughout, \emph{exact POET} means~\eqref{eq:poet} evaluated with the exact sample eigendecomposition and the specified threshold rule. The \emph{diagonal-residual estimator} retains $C_k$ and only the diagonal of $R$.

For positive retained eigenvalues, one normalisation of the $T\times k$ matrix of estimated factor scores and the $p\times k$ matrix of estimated loadings is
\begin{equation}\label{eq:loadings}
 \widehat F=XV_k\widehat\Lambda_k^{-1/2},\quad
 \widehat B=V_k\widehat\Lambda_k^{1/2},\quad
 \frac{\widehat F^\top\widehat F}{n}=I_k.
\end{equation}
It follows that $\widehat B\widehat B^\top=C_k$ and $\widehat F\widehat B^\top=XV_kV_k^\top$. Classical loadings require the entries and scale of $V_k$ and $\widehat\Lambda_k$, and factor scores additionally require multiplication by the observations. A quantum state that encodes an eigenvector (Section~\ref{sec:access}) supplies neither the loadings nor the scores automatically.

\subsection{Population targets and the benchmark theorem}

Four matrices enter the comparison. The model specifies the common covariance $C_f$. At the population level PCA instead gives $C_\Sigma=\Gamma\Lambda\Gamma^\top$, where $\Gamma$ contains the leading $k$ eigenvectors of $\Sigma$ and $\Lambda$ their eigenvalues. Its sample counterpart is $C_k$, and the algorithm returns an approximation $\widetilde C$ to $C_k$. Reading from the computation back to the model gives
\[
\begin{aligned}
 \widetilde C-C_f={}&
 \underbrace{(\widetilde C-C_k)}_{\text{numerical error}}
 +\underbrace{(C_k-C_\Sigma)}_{\text{sampling error}}\\
 &+\underbrace{(C_\Sigma-C_f)}_{\text{population discrepancy}} .
\end{aligned}
\]

Only the first term responds directly to greater computational precision. The last can persist as $T$ grows at fixed $p$. For instance, if $\Sigma_u=\sigma_u^2I$ and $C_f$ has rank $k$, then $C_\Sigma=C_f+\sigma_u^2P_f$, where $P_f$ projects onto the range of $C_f$.

To see why $\log p$ appears, suppose for illustration that each entry of $S-\Sigma$ exceeds $t$ in absolute value with probability at most $2\exp(-cTt^2)$ at the relevant scales, for some $c>0$. A union bound over at most $p^2$ entries gives
\[
 \Pr\{\maxn{S-\Sigma}>t\}\leq 2p^2\exp(-cTt^2).
\]
Taking $t$ to be a sufficiently large multiple of $\bpT$ controls all entries at once. We write $Z=O_{\mathbb P}(\bpT)$ when $Z/\bpT$ is bounded in probability. This rate alone fixes no finite-sample multiplier.

Suppose $C_f$ has fixed rank $k$, positive eigenvalues of order $p$ and bounded diagonal entries, and $\opn{\Sigma_u}$ is bounded. The boundary gap $\lambda_k(\Sigma)-\lambda_{k+1}(\Sigma)$ then separates the retained subspace from its complement. Internal gaps among the first $k$ eigenvalues matter only when we seek individual directions. If $\maxn{S-\Sigma}=O_{\mathbb P}(\bpT)$ and $\bpT\to0$, Appendix~A.6 of the supplement gives
\[
\begin{aligned}
 \maxn{C_k-C_\Sigma}&=O_{\mathbb P}(\bpT),\\
 \maxn{C_\Sigma-C_f}&=O(p^{-1/2}).
\end{aligned}
\]
An entrywise numerical error of order $\bpT$ therefore gives an error of order $\wpT$ relative to $C_f$, even with ties in the leading block.

\textit{Pilot conditions.} A pilot is an initial estimate used to construct the regularised covariance. Theorem~2.1 of \citet[p.~1391]{elliptical} allows separate pilots $\widehat\Sigma_{\rm pilot}$, $\widehat\Gamma_{\rm pilot}$ and $\widehat\Lambda_{\rm pilot}$ for the population covariance, its leading eigenvectors and its leading eigenvalues. Perturbation bounds for individual eigenvectors use gaps of order $p$ between each retained direction and the rest of the spectrum. Distinct spikes of order $p$ can have small gaps (supplement, Appendix~A.6). With the eigenvector signs aligned, equation~(1.6) of that paper gives the sufficient conditions
\begin{equation}\label{eq:poet-pilots}
\begin{aligned}
 \maxn{\widehat\Sigma_{\rm pilot}-\Sigma}&=O_{\mathbb P}(\bpT),\\
 \maxn{(\widehat\Lambda_{\rm pilot}-\Lambda)\Lambda^{-1}}&=O_{\mathbb P}(\bpT),\\
 \maxn{\widehat\Gamma_{\rm pilot}-\Gamma}&=O_{\mathbb P}(\bpT/\sqrt p).
\end{aligned}
\end{equation}
For this comparison we take $k$ fixed and $k\leq T\leq p$. The leading eigenvalues (the spikes) are distinct and proportional to $p$. The remaining eigenvalues are bounded above and away from zero, and their mean converges to a positive constant as $p$ grows. The entries of $B$ and the operator norms of $\Sigma_u$ and $\Sigma_u^{-1}$ are bounded. The leading eigenvectors are then delocalised, in the sense that their largest coordinates are $O(p^{-1/2})$. Residual sparsity is measured by $m_p=\max_i\sum_j|\sigma_{u,ij}|^q$ for $0\leq q\leq1$, where the sum counts nonzero entries when $q=0$.

\textit{Statistical guarantees.} With correlation-scaled adaptive thresholding at a level of order $\wpT$ and $m_p\wpT^{1-q}=o(1)$, the estimated covariance has maximum-entry error $O_{\mathbb P}(\wpT)$. The thresholded residual, its inverse and the inverse of the full estimate attain operator-norm error $O_{\mathbb P}(m_p\wpT^{1-q})$. The convergence condition excludes $q=1$ here, since each residual variance is bounded away from zero and contributes to its row sum. The authors also bound the relative Frobenius loss of the full estimate, which they write $\widehat\Sigma^{\mathcal T}$. In their notation,
\[
\begin{aligned}
 \norm{E}_\Sigma&=p^{-1/2}\norm{\Sigma^{-1/2}E\Sigma^{-1/2}}_F,\\
 \norm{\widehat\Sigma^{\mathcal T}-\Sigma}_{\Sigma}
 &=O_{\mathbb P}\!\left(\frac{\sqrt p\,\log p}{T}
           +m_p\wpT^{1-q}\right).
\end{aligned}
\]
Under the stated sparsity condition, the bound tends to zero if $\sqrt p\,\log p/T\to0$. This relative Frobenius loss measures the error after whitening by the population covariance. It gives less weight to high-variance directions and generally differs from $\norm{E}_F/\norm{\Sigma}_F$. Using $\Sigma_u$ in place of $\Sigma$, which omits $C_f$ altogether, incurs relative Frobenius loss of at most $\sqrt{k/p}$, because $\Sigma^{-1/2}C_f\Sigma^{-1/2}$ has rank at most $k$ and eigenvalues in $[0,1]$. We therefore also examine errors in the common component and in the decisions based on the estimate.

\citet[Section~3]{elliptical} verify the sample-covariance pilot bounds when the whitened observations are independent, identically distributed sub-Gaussian vectors with identity covariance and satisfy the quadratic-form concentration condition of their Assumption~3.1. For heavy-tailed elliptical observations, they use robust marginal estimates and rank-based pilots (their Section~4). Section~\ref{sec:budget} compares two ways to preserve statistical accuracy on a given panel. An algorithm that returns individual eigenpairs can be calibrated to the last two bounds in~\eqref{eq:poet-pilots}. The residual step uses the eigenpairs through $C_k$. One can also estimate a subspace and the covariance within it, then use an entrywise error bound for the reconstruction. These conditions suffice for the guarantees stated here.

\subsection{Threshold choice and the running illustration}

\citet[equation~(2.6)]{poet} illustrate correlation scaling. They also analyse the threshold $c_\tau\sqrt{\widehat\theta_{ij}}\,\wpT$, where $\widehat\theta_{ij}$ estimates $\operatorname{Var}(u_{ti}u_{tj})$. Computing this scale requires the residual observations. The same paper selects $k$ by a Bai--Ng information criterion \citep{baing} and chooses $c_\tau$ by multifold cross-validation over values that give a positive-definite residual estimate \citep[Sections~2.4 and 4.1--4.2]{poet}. Their historical portfolio application uses soft thresholding with cross-validated thresholds \citep[Section~7.2]{poet}. Entrywise thresholding can produce indefinite estimates in finite samples. Comparisons of numerical implementations should therefore use the same $k$, threshold rule and treatment of small eigenvalues. For rolling data, these choices can be made on past training windows using time-ordered validation. Table~\ref{tab:assumptions} summarises the assumptions behind the classical benchmarks.

A positive-definite thresholded residual remains positive definite after addition of a positive semidefinite common component. The converse can fail. Our simulations and historical comparisons test the assembled covariance. Passing that test alone establishes neither positivity of the residual nor the sufficient threshold margin in Section~5.3. The portfolio rankings apply to the specified rules and repairs. Re-selecting thresholds by time-ordered cross-validation would evaluate a different estimator.

In the \emph{band design}, each panel contains $T=252$ observations of $p=500$ variables. We draw one loading matrix per panel, with independent entries uniform on $[-\sqrt3,\sqrt3]$ and scaled by $p^{(s-1)/2}$. Conditional on this matrix, the observations are independent before demeaning. The $k=3$ independent Gaussian factors have variances $1$, $0.6$ and $0.3$, and the common eigenvalues are of order $p^s$. We generate 100 panels at each of three strengths. The pervasive case $s=1$ matches the theorem's factor-strength assumption. The cases $s=0.75$ and $s=0.5$ examine the numerical tolerances when the common eigenvalues grow more slowly. The Gaussian residuals have unit variance and correlation $0.33/(1+0.33^2)\simeq0.298$ between neighbouring variables, with all other residual correlations zero. At these dimensions $\bpT=0.157$ and $\wpT=0.202$ to three decimals. In the numerical comparisons, we count an estimate as positive definite when its smallest eigenvalue exceeds $10^{-8}$ in covariance units. Section~\ref{sec:portfolio} also considers a design with correlated pairs of variables with unequal variances. Appendix~D of the supplement gives the simulation details and a variant with Gaussian loadings.

\begin{table*}[t]
\caption{Representative assumptions behind classical covariance benchmarks.}\label{tab:assumptions}
\small
\begin{tabularx}{\textwidth}{@{}P{3.2cm}YY@{}}
\toprule
Stage & Factor strength and sparsity & Tails and time dependence \\
\midrule
Linear and nonlinear shrinkage \citep{lw04,lw12,lw20} & The basic shrinkage rule requires neither pervasive factors nor sparse residuals. Nonlinear results depend on the spectral and large-dimensional regime. & Moment and sampling assumptions depend on the theorem. The independent standardised-input models used for spectral asymptotics give no guarantee under arbitrary serial dependence. \\
PCA factor extraction \citep{poet} & A fixed number of pervasive factors with leading eigenvalues of order $p$, together with a bounded residual spectral norm, allows the common and idiosyncratic components to be separated. & The original POET theory controls the tails of factors and errors and assumes stationarity with strong mixing. \\
Adaptive residual thresholding \citep{cai,poet} & The idiosyncratic covariance remaining after factor removal is approximately row-sparse. Positive definiteness matters for precision estimation. & Correlation scaling uses the residual diagonal. Product-variance scaling also needs concentration of residual products. Dependence can change the calibration. \\
Generic POET pilots \citep{elliptical} & Pervasive spikes and bounded loadings. Conditional sparsity limits the number of large residual covariances in each row. & Section~3 treats independent, identically distributed observations that satisfy sub-Gaussian and quadratic-form concentration conditions after whitening. Section~4 uses rank-based pilots and robust marginal scales for independent elliptical observations. \\
\bottomrule
\end{tabularx}
\end{table*}


\section{Quantum computation in matrix terms}\label{sec:access}

\begin{figure*}[t]
\centering
\includegraphics[width=.86\textwidth]{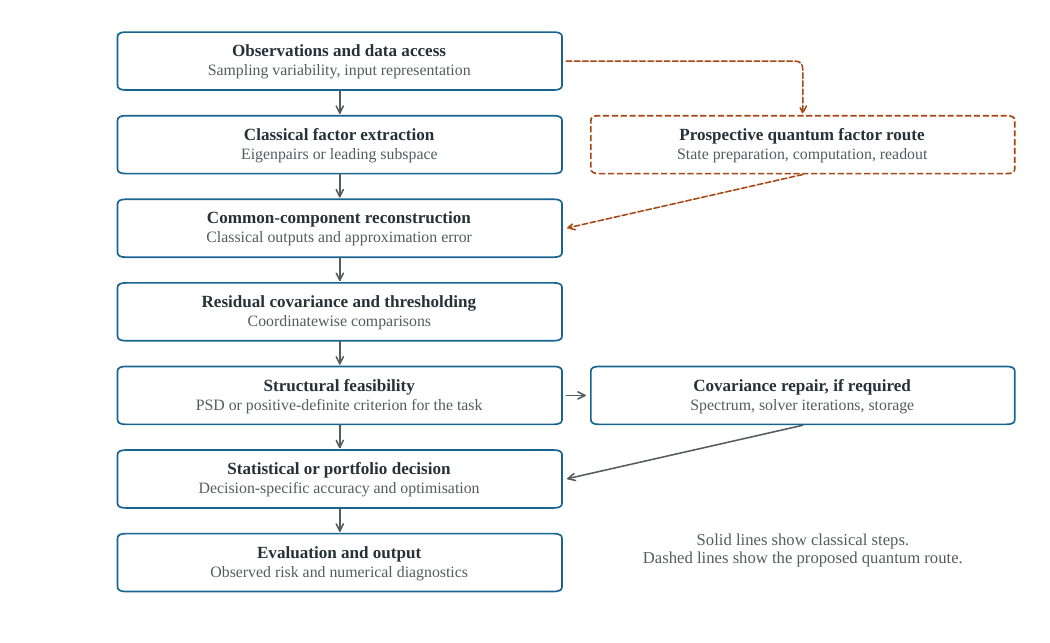}
\caption{From classical observations to an evaluated covariance-based decision. The solid path shows the classical calculation. The dashed path replaces factor extraction with a quantum routine. Given a numerical basis and the data, either route can use direct compression or least-squares regression. Both must account for checks and repairs.}
\label{fig:workflow}
\end{figure*}

In Figure~\ref{fig:workflow}, the dashed path returns to the classical calculation when the analyst has a basis $W$ in classical coordinates and can form the scores $XW$ for compression or regression. A quantum state encoding a direction does not by itself supply these coordinates.

The guarantees in Sections~\ref{sec:methods} and~\ref{sec:evidence} depend on how the algorithm accesses the observations and how the analyst can use its output. \citet{nielsenchuang} give the general theory, and \citet{wang2012}, \citet{wangsong} and \citet{lopatnikova} give introductions written for statisticians.

\subsection{States, measurement, and the meaning of an output}

A register of $m$ quantum bits (qubits) has state space $\mathbb C^{2^m}$. A pure state is a unit vector, defined up to an overall phase. Its coordinates are called amplitudes. A vector with nonzero amplitudes on several basis indices is a superposition of those indices. A real unit vector $v\in\R^p$ thus fits in $\lceil\log_2 p\rceil$ qubits after zero padding. This counts storage for one state. Preparing it from observations and reading its coordinates take additional work.

A unitary matrix preserves inner products. A quantum circuit acts coherently when it operates on the superposition while preserving the relative phases needed for later measurement. A unitary operation is reversible by applying its adjoint. A controlled operation applies a transformation conditional on an auxiliary bit, which may itself be in superposition.

Measuring $v$ in the standard basis returns index $i$ with probability $|v_i|^2$. Repeated preparations and measurements can estimate these probabilities. Relative signs require a different measurement. For real amplitudes, the basis vectors $(e_i+e_j)/\sqrt2$ and $(e_i-e_j)/\sqrt2$, where $e_i$ is the $i$th coordinate vector, have probabilities $(v_i+v_j)^2/2$ and $(v_i-v_j)^2/2$. Their difference is $2v_iv_j$. This combination of amplitudes before squaring is interference. Reconstructing a classical description of the state from measurements is called tomography.

Preparing pure vectors $\psi_t$ with probabilities $\pi_t$ gives an ensemble described by its density matrix $\rho=\sum_t\pi_t\psi_t\psi_t^*$, where $*$ denotes conjugate transpose. The density matrix is positive semidefinite and has trace one. An ensemble with density matrix of rank greater than one is a mixed state. A purification is a pure state on a larger register whose density matrix reduces to $\rho$ when its auxiliary register is ignored. A projection onto a unit vector $w$ succeeds with probability $w^*\rho w$, or $w^\top\rho w$ for real inputs.

Repeated preparation reduces measurement error on a fixed panel while leaving its sampling uncertainty unchanged. Below we count state copies, circuit calls, gates or classical operations as specified by the source. The notation $\widetilde O$ suppresses logarithmic factors.

\subsection{What it means to access a classical dataset}

Consider an algorithm that queries $X_{ti}$. A classical array lets us retrieve the entry at a specified address. A quantum \emph{oracle} for the entries is a circuit that writes the value into a register and can do so coherently on a superposition of addresses $(t,i)$. A circuit that prepares normalised rows, a sampler with row probabilities proportional to squared norms and an oracle that locates nonzero entries of a sparse matrix each supply a different operation. Their construction and update costs can differ substantially.

Quantum random-access memory (QRAM) allows coherent addressing. Storing the indices in a few qubits tells us little about the cost of this memory \citep{qram}. One construction uses a tree of partial sums of squared entries for fast row-state preparation with QRAM. Building the tree takes time proportional to the number of nonzero entries, up to logarithmic factors \citep{kp17}.

Reading an arbitrary dense dataset to build an exact representation ordinarily costs at least its input size. An amortised application may distribute this cost over repeated queries, but it must specify how many queries occur before the data change. Rolling covariance windows require updates to the mean, norms, and data structure. A favourable per-query complexity after preprocessing should therefore be reported alongside the preprocessing and update costs. Classical comparators should receive analogous preprocessing and sampling access when appropriate \citep{aaronson,tang}.

\subsection{Three primitives in statistical terms}

\subsubsection{Amplitude estimation}
Suppose a circuit prepares a state and a marking function flags the outcome of interest. If this outcome has probability $a$, the projection of the state onto the marked subspace has norm $\sqrt a$. Observing the outcome in $N$ independent runs estimates $a$ with standard error $\sqrt{a(1-a)/N}$. Amplitude estimation with parameter $N$ returns $\widetilde a$ with
\begin{equation}\label{eq:ae}
 |\widetilde a-a|\leq\frac{2\pi\sqrt{a(1-a)}}{N}+\frac{\pi^2}{N^2}
\end{equation}
with probability at least $8/\pi^2$ \citep[Theorem~12]{brassard}. For fixed success probability this absolute-error bound scales as $1/N$. The sampling comparison above gives a standard error. The theorem counts $N$ evaluations of the function that marks the outcome. Each coherent iteration also applies the preparation circuit and its inverse. A collection of independently prepared copies supports repeated measurements but cannot implement the inverse circuit.

\subsubsection{Phase estimation and qPCA}
Evolution under a symmetric matrix $A$ for time $t$ means applying $e^{iAt}$. An eigenvector with eigenvalue $\lambda_j$ acquires the phase $e^{i\lambda_jt}$. Phase estimation uses controlled applications of this evolution to estimate $\lambda_j$ within a known interval that rules out ambiguity from phases differing by multiples of $2\pi$. Finer precision requires a proportionally longer total evolution time. In an ideal spectral measurement, a simple eigenvalue $\lambda_j$ with unit eigenvector $v_j$ occurs with probability $|v_j^*\psi|^2$ on pure input $\psi$ or $v_j^*\rho v_j$ on mixed input $\rho$. For a repeated eigenvalue one sums over an orthonormal basis of its eigenspace. The conditional state then lies in the measured eigenspace. At finite phase resolution, several eigenvalues can give the same recorded outcome, leaving a state with components in several eigenspaces. In qPCA, $A=\rho$ and copies of $\rho$ are used to simulate the evolution \citep{lloyd}.

\subsubsection{Block encodings and singular value transformation}
A block encoding is a larger unitary matrix in which fixing the auxiliary input and output indices selects a block equal to $A/\beta$, up to a specified error. The normalisation $\beta$, the cost of applying the unitary and its inverse, and the preparation of its auxiliary states are part of the input model. Quantum singular value transformation (QSVT) applies suitable polynomial transformations to the singular values of the encoded block \citep{qsvt,martyn}. This permits spectral filtering and inversion once the encoding and filter have been constructed. The rotation in Section~\ref{sec:budget}.1 illustrates why a spectral filter generally cannot implement entrywise thresholding.

For covariance problems, an algorithm should identify whether it accesses $X$, $S$, a regularised estimate, or a low-rank-plus-sparse representation. Assuming an oracle for a completed estimator can bypass the principal estimation task. Similarly, low algebraic rank does not automatically provide a cheap circuit for a dense loading matrix. Complexity statements must retain their dependence on normalisation, precision, rank or effective rank, spectral gaps, and condition numbers.

\subsection{Covariance as a density matrix}

For centred rows $x_t^\top$ of $X$, assume $\norm{X}_F>0$ and ignore zero rows in state preparation. Mixing the normalised rows $x_t/\norm{x_t}_2$ with probabilities proportional to their squared norms gives
\begin{equation}\label{eq:rho}
 \rho=\sum_{t=1}^T\frac{\norm{x_t}_2^2}{\norm{X}_F^2}\,
 \frac{x_tx_t^\top}{\norm{x_t}_2^2}
 =\frac{X^\top X}{\norm{X}_F^2}=\frac{S}{\tr S}.
\end{equation}
The factor $1/n$ in $S$ cancels. A purification has amplitudes $\Psi_{ti}=X_{ti}/\norm{X}_F$ on pairs of row and variable indices. Ignoring the row register gives
\[
 \rho_{ij}=\sum_t\Psi_{ti}\overline{\Psi_{tj}}
          =\frac{(X^\top X)_{ij}}{\norm X_F^2}
\]
for real $X$. Uniformly mixing the normalised rows instead discards their relative magnitudes and generally changes the matrix. Omitting centring gives uncentred second moments. \citet{gordon} study preparation of the covariance state used by qPCA. Statistical regularisation remains a separate step.

Example~\ref{ex:three} makes the measurement concrete. Treat each displayed covariance as a Gram target. The trace is five, and an ideal spectral measurement of the normalised matrix gives the leading eigenvalue $3/5$ with probability $3/5$ when the input state is $\rho$. Both targets give the same distribution of measured eigenvalues. A projection onto the direction $(0,1,1)^\top/\sqrt2$ instead succeeds with probability $0.30$ or $0.10$. Multiplying by the trace and by $\norm a_2^2=1/2$ returns the two portfolio variances, $0.75$ and $0.25$. When either matrix is the empirical covariance, the sample variance of the averaged second and third series gives the same scalar directly. Section~\ref{sec:scalar} compares the quantum variance measurement with direct evaluation of the same scalar at a specified tolerance.

The density matrix has unit trace, so the covariance scale $\trS=\tr S$ must be retained or estimated separately. Its eigenvectors coincide with those of $S$, but its eigenvalues are $\widehat\lambda_j/\trS$. An additive accuracy $\varepsilon_\rho$ in a normalised eigenvalue corresponds to accuracy $\trS\varepsilon_\rho$ in the original covariance units, before accounting for trace-estimation error. Likewise, the normalised eigengap is the original gap divided by $\trS$. These scaling relations matter when a theorem's precision is expressed in units of the density matrix.

Repeated copies of $\rho$ are a computational resource. Density-matrix exponentiation and its refinements quantify how copies can simulate evolution under a density matrix \citep{lloyd,kimmel,go}. Such copy complexity should not be confused with the statistical sample size $T$. Copies prepared from a fixed return panel retain that panel's sampling error.

\subsection{Readout and the meaning of a usable output}

Coordinatewise signs require an interference measurement or tomography. Overall sign is irrelevant for $vv^\top$, but relative signs are indispensable for its off-diagonal entries.

An explicit dense symmetric covariance has $p(p+1)/2$ distinct entries. Merely writing these entries imposes a quadratic output-size cost, apart from their precision. A classical loading matrix has $pk$ entries. A representation $U\Lambda U^\top+R$ can instead use $O(pk+\nnz(R))$ stored values, where $\nnz(R)$ counts the explicitly represented nonzero entries, but discovering its support is a separate problem. The output size alone precludes a polylogarithmic cost in $p$ for printing an arbitrary dense covariance. Polynomial improvements and gains for selected functionals remain possible.

For a single set of portfolio weights the requested output can be a scalar, and a classical calculation can return that scalar directly. A risk system that stores all covariances for later allocations has a different readout requirement.

If the trace is also approximate, let $|\widetilde\trS-\trS|\leq\eta_{\mathrm{tr}}$. For a unit-trace representation error $\norm{\widetilde\rho-\rho}\leq\varepsilon_\rho$ in any specified matrix norm, the triangle inequality gives
\begin{equation}\label{eq:cov-scale}
 \norm{\widetilde\trS\widetilde\rho-S}
 \leq (\trS+\eta_{\mathrm{tr}})\varepsilon_\rho+\eta_{\mathrm{tr}}\norm{\rho}.
\end{equation}
A method that controls a different norm or returns only a state or projector needs an additional argument before this bound can be used. If centring or the trace is itself estimated, its cost and error belong in the account. Appendix~C of the supplement records the output guarantee and access model for each primitive.

\section{What the published routines deliver}\label{sec:methods}

\subsection{Moment estimation and Gram-matrix computation}\label{sec:moment-methods}

For variables $U,V$ with finite second moments,
\[
 \operatorname{Cov}(U,V)=\E[UV]-\E[U]\,\E[V].
\]
For centred variables only the cross-moment remains. Quantum mean estimation offers one way to compute this moment. \citet{mean} study multivariate mean estimation under coherent access models and establish improvements in specific precision and dimension regimes. The cost changes with the dimension and variability of the output vector.

Conditional on the centred panel, draw a row $I$ uniformly and form the vector $Y$ with coordinates $Y_{ij}=(T/n)x_{Ii}x_{Ij}$ for $i\leq j$. Its $m=p(p+1)/2$ means are the distinct entries of $S$, since
\[
 \E_I Y_{ij}=\frac{1}{n}\sum_{t=1}^T x_{ti}x_{tj}=S_{ij}.
\]
Additional row draws reduce computational uncertainty about $S$ while leaving the sampling error of $S$ unchanged.

Theorem~3.4 of \citet{mean} assumes coherent row sampling and a circuit that writes the product vector in binary form. Write $\Sigma_Y$ for the covariance of $Y$ under row sampling. With probability at least $1-\delta$ the largest coordinate error is at most $\sqrt{\tr(\Sigma_Y)}\log(m/\delta)/N$. The sampling and evaluation circuits are used $\widetilde O(N)$ times for $N\geq\log(m/\delta)$. If the coordinate variances are uniformly bounded then $\tr(\Sigma_Y)=O(p^2)$, so $N$ of order $(p/\bpT)\log(m/\delta)$ suffices for error $\bpT\leq1$. The source also compares quantum and classical costs at lower precision for Euclidean error (Theorem~3.5). Its conclusion does not give the same comparison for a maximum-entry tolerance. Section~\ref{sec:evidence} evaluates the maximum-entry bound on the running example. Population inference also requires control of the sampling error of the products, centring and dependence between observations.

Approximate matrix multiplication offers a second route because $S=X^\top X/n$. \citet{apers} develop both randomised and quantum approximate multiplication algorithms, with a matched pair of bounds for maximum-entry error that Section~\ref{sec:evidence} evaluates for a Gram matrix. Such results are relevant to Gram construction, with the applicable norm, access model, and precision retained. A matrix approximation guarantee becomes a covariance-estimation result only after it is combined with a sampling model and an error budget. This route may avoid eigenvector reconstruction when the desired result is a small set of moments, but constructing all entries still incurs their output cost.

There is also prior work that explicitly estimates covariance parameters within a statistical model. Quantum expectation-maximisation for Gaussian mixtures estimates mixture parameters, including component covariances, under quantum access to a dataset \citep{qem}. The algorithm's favourable dependence on the number of observations coexists with polynomial dependence on feature dimension and other parameters. Its Lemma~4.7 gives classical component-covariance updates close in Frobenius norm to the corresponding expectation-maximisation updates, under its centroid and access assumptions. An error bound relative to the population component covariances would require a separate sampling argument. This is a direct precedent for quantum estimation of covariance parameters. A mixture component describes one distribution in a population. In equation~\eqref{eq:factor} the common and residual components both contribute to the covariance of the same observation.

\citet{rebentrost} give two covariance input models within a portfolio algorithm. In the first, coherent access to historical prices is used to prepare a state whose reduced density matrix is the normalised empirical covariance of returns (Section~III.B and equation~(14) of their 2018 preprint). In the second, an oracle returns the entries of a covariance matrix that has already been computed (Section~III.D and equation~(16) of that version). The first is a construction of $\rho$ in equation~\eqref{eq:rho} from raw observations. Neither regularises the estimate, and the unresolved step is regularised factor and residual estimation from finite observations.

\subsection{qPCA and classical eigenvector recovery}

The original qPCA proposal uses access to copies of a density matrix to obtain spectral information through simulated evolution and phase estimation \citep{lloyd}. Applied to equation~\eqref{eq:rho}, this concerns the empirical covariance's eigenstructure. In the idealised spectral-measurement picture, eigenvectors appear as states with weights determined by the spectrum of $\rho$ or by the chosen input state's overlaps. A component of small weight may be expensive to obtain repeatedly, and resolving close eigenvalues requires sufficient precision. A classical table of loadings requires measurements that recover the coordinates. Two covariance-preparation papers illustrate the distinction. In their abstract, \citet{ningyang} describe preparing a covariance state using amplitude estimation and applying it to PCA and Mahalanobis distances. Given circuits for preparing the normalised observations, \citet[Lemma~8]{nghiem} builds a block encoding of their centred, weighted covariance. In both cases the encoded covariance can be used by another quantum circuit. To estimate a sparse residual, the analyst still needs access to covariances between the original variables.

Classical PCA and exact qPCA applied to the same $S$ target the same eigenspaces. Quantum computation does not by itself correct inconsistent sample eigenvectors or noisy empirical eigenvalues in a high-dimensional regime \citep{paul}. A statistical improvement must come from a different estimator, different accessible data, or a computational budget that permits a better estimation procedure. Numerical approximation can itself regularise a problem, but that effect requires analysis and a matched classical comparison.

In the singular value decomposition (SVD) of $X$, each positive singular value $\sigma_j$ and its right singular vector $v_j$ satisfy $X^\top Xv_j=\sigma_j^2v_j$. Thus $v_j$ is a sample covariance eigenvector with eigenvalue $\sigma_j^2/n$. \citet[Theorem~12]{bellante} obtain classical approximations to individual right singular vectors with $\ell_2$ error under efficient coherent access to the data matrix, and can also estimate the singular values. Their Corollary~13 replaces the $\ell_2$ guarantee by an $\ell_\infty$ guarantee, and removes an explicit vector-dimension factor when the error tolerance and access parameters are held fixed. At the coordinate accuracy sufficient for POET, the readout factor depends on $p$ through that tolerance (Section~\ref{sec:spectral}). An absolute singular-value error $\Delta_\sigma$ contributes at most $(2\sigma_j+\Delta_\sigma)\Delta_\sigma/n$ to its covariance eigenvalue error.

\citet[Corollary~4.3]{chen} return an explicit orthonormal basis $W$ for the leading subspace with operator-norm projector error. This uses coherent access to entries of a supplied matrix, a known gap at the subspace boundary, and QRAM for the reported runtime. The boundary gap separates the $k$th and $(k+1)$st eigenvalues. For individual singular vectors, the phase-estimation resolution must also separate the retained singular directions, as discussed by \citet[Section~6]{bellante}. In a repeated singular-value block the data identify a subspace and admit multiple bases. A boundary gap alone controls separation of the retained subspace from the remaining spectrum. A proven difference between quantum and classical query counts for a supplied matrix leaves open the cost of constructing those entries from observations.

For factor estimation the practical question is whether eigenvectors can be recovered in the required norm, at the required scale, and at lower total cost than a strong classical alternative. Rotations within a nearly degenerate factor subspace may be harmless for $C_k$ while individual loading estimates are unstable. Subspace loss and low-rank reconstruction loss can thus be more appropriate than comparing component vectors one at a time. Section~\ref{sec:budget} makes this precise.

Among financial applications, \citet{martin} connect qPCA to volatility factors in a Heath--Jarrow--Morton setting and report results on the five-qubit IBMQX2 device for $2\times2$ and $3\times3$ correlation matrices of historical forward rates. \citet[Section~V]{dri} examine the path from covariance preparation to eigenvector recovery for a synthetic $2\times2$ matrix, on an ideal simulator and on the seven-qubit IBM Perth device. They report hardware amplitude estimates close to the simulation and worse results for the deeper circuit that recovers relative signs, in qualitative terms. The second finding qualifies what eigenvector recovery means for signed loadings, since squared amplitudes do not determine the products of loading coordinates. These are genuine links between quantum spectral procedures and financial covariance information. They do not establish the large-$p$, finite-$T$ statistical properties of an approximate factor covariance estimator.

\subsection{Variational reconstruction and low-rank-plus-sparse methods}

Variational reconstruction adjusts circuit parameters to fit a supplied covariance or its observed entries. \citet{soloviev} call their two methods the C-Estimator and the E-Estimator. The first fits a triangular factor $L$ and returns $LL^\top$. The second fits entries using expected values of circuit measurements, with a sufficient condition for positive semidefiniteness in their Theorem~III.1. Their synthetic experiments assess fit, low-rank approximation and completion. Statistical inference from a return panel would also require a sampling model.

Stable robust PCA treats the sparse term as corruption. \citet[Theorem~1]{majumdar} bound Frobenius recovery of low-rank signal and sparse anomalies conditional on approximating a classical solution. Their noisy simulations time spectral steps and exclude state preparation and mitigation. \citet{tomeo} use quantum annealing, which searches for low-energy configurations of an encoded optimisation problem, for robust $\ell_1$-PCA. In a factor covariance model, residual dependence is part of the quantity to retain. Treating it as noise to discard would give the wrong portfolio variance in Example~\ref{ex:three}.

\subsection{Spectral regularisation and inverse actions}

Spectral shrinkage is structurally closer to QSVT than entrywise residual thresholding. If an appropriate block encoding is available and a filter can be approximated efficiently on its spectral interval, it may be possible to apply a regularised covariance or inverse without printing the matrix. Quantum regularised least-squares algorithms provide relevant constructions \citep{qrls}. A nonlinear shrinkage rule may depend on the full empirical spectrum. Estimating and supplying those quantities remains part of the calculation.

For a specified vector $h\ne0$, the inverse action of an invertible matrix $A$ is $y=A^{-1}h$. Under suitable access and conditioning assumptions, quantum linear-system algorithms prepare a state approximating $y/\norm y_2$ \citep{hhl,cks,costa}. This state can serve in a subsequent expectation or overlap calculation. Recovering the length and classical coordinates of the vector requires additional work. The relevant classical comparison targets the same vector or risk functional.

\subsection{What the existing evidence establishes}

Table~\ref{tab:methods} identifies the output and access assumptions for each class of routine. The hardware experiments above show what measurements recovered from small covariance matrices. The spectral approximation results give accuracy and resource bounds for algorithms with specified access to their input. Applying either result to a return panel requires an account of how the observations enter the computation and what the measured output supplies to the estimator. Appendix~E of the supplement gives the study-level evidence.

\begin{table*}[t]
\caption{What the published routines return and how the output relates to a covariance estimate. The input models differ across rows, precluding a direct ranking by cost.}\label{tab:methods}
\small
\begin{tabularx}{\textwidth}{@{}P{4.4cm}P{5.6cm}Y@{}}
\toprule
Method & Input and returned object & Statistical interpretation \\
\midrule
Covariance-state preparation and qPCA \citep{gordon,lloyd,rebentrost} & Preparation maps a centred panel to $\rho=S/\tr S$. Given copies of $\rho$, qPCA encodes spectral information in quantum states. & An encoding of the empirical covariance. Centring, scale, and classical readout remain separate obligations. \\
Classical spectral output \citep{bellante,vanapeldoorn,chen} & Coherent access to $X$, its covariance entries, or individual eigenstate circuits. Output consists of singular vectors and values, amplitudes, or a subspace basis. & Access, the error norm and the spectral gaps determine whether each output supplies the factor pilot (Section~\ref{sec:spectral}). \\
Moment and product estimation \citep{kothari,mean,apers} & Estimates classical moments or a matrix product using coherent access to a distribution or to the matrix factors. & A route to empirical covariances. Population error needs a separate sampling analysis. \\
Quantum expectation-maximisation \citep{qem} & Updates classical mixture parameters from observations and the current fit. & Component covariances within a mixture. The guarantee concerns each update. \\
Variational fitting \citep{soloviev} & Fits or completes a matrix from supplied covariance entries. & Fit to a supplied target, which differs from sampling error. \\
Stable robust PCA \citep{majumdar} & Separates a fully observed corrupted matrix into a low-rank signal and sparse anomalies. & The sparse term is corruption to be removed, whereas POET retains its sparse term as covariance. \\
Robust principal components \citep{tomeo} & Uses quantum annealing to extract principal components under a robust $\ell_1$ criterion. & Robust subspace extraction. Estimating the structured residual covariance remains a separate step. \\
Spectral filtering and inverse actions \citep{qsvt,qrls,hhl,cks,costa} & Transforms an encoded operator or applies its inverse to a specified state. & The regularisation rule and the final decision still have to be specified. \\
Small device demonstrations \citep{martin,dri} & Estimates principal components of correlation matrices of dimension two or three. & The demonstrations concern only small matrices. \\
\bottomrule
\end{tabularx}
\end{table*}

The closest precedents solve different parts of the problem. Covariance preparation starts from observations and returns an encoded empirical matrix. Variational completion starts from covariance entries. Stable robust PCA models sparse contamination of an observed matrix. Among the records examined, we found no quantum study that combines a factor covariance estimate from a classical panel, explicit treatment of residual dependence, a statistical guarantee and an end-to-end comparison at the corresponding accuracy. Appendix~E of the supplement describes how we selected and assessed these studies.

\section{Error budgets for a POET-type estimator}\label{sec:budget}

\subsection{Why residual thresholding depends on the coordinates}

The leading eigenpairs give the sample loadings in equation~\eqref{eq:loadings}. To complete equation~\eqref{eq:poet}, we must also form the residual in the original variables, threshold its entries and return the resulting estimate in a usable form. A routine that represents $C_k$ as an operator can serve this purpose if subsequent steps can use that representation.

There is a structural obstacle to treating thresholding as another spectral filter. For a spectral function $f$, one has $f(ORO^\top)=Of(R)O^\top$ for orthogonal $O$ and symmetric $R$ in the domain of $f$. Coordinatewise thresholding generally lacks this property. Rotating $\operatorname{Diag}(2,1)$ by $45^\circ$ gives a matrix with diagonal entries $3/2$ and off-diagonal entries $1/2$. A fixed absolute hard threshold of $0.6$ on the off-diagonal covariances removes those off-diagonal entries, whereas thresholding $\operatorname{Diag}(2,1)$ changes nothing and rotating the result keeps them. The purpose of thresholding is to exploit small covariances between the original variables, so the coordinate system is substantive. QSVT on $R$ alone consequently does not implement the usual POET thresholding rule. An entry-oracle construction or a different nonlinear encoding would need its own algorithm, resource bound, and statistical justification.

\subsection{Reconstructing the common covariance}

Because equation~\eqref{eq:poet} involves $V_k$ and $\widehat\Lambda_k$ only through $C_k$, an approximate spectral routine is useful to the extent that it yields a matrix $\widetilde C$ close to $C_k$ entry by entry. Two kinds of classical output lead to such a matrix. The first consists of individual eigenvectors and their eigenvalues. We align each estimated vector with its reference by choosing an overall sign.

\begin{lemma}[Error from sign-aligned eigenvectors and eigenvalues]\label{lem:eigen}
Let the eigenvalues $\widehat\lambda_j$ be nonnegative and the vectors $v_j$ have unit norm. Define
\[
 C_k=\sum_{j\leq k}\widehat\lambda_jv_jv_j^\top.
\] Suppose that $\widetilde\lambda_j$ and $\widetilde v_j$ satisfy, for some signs $s_j\in\{-1,1\}$,
\[
 \norm{s_j\widetilde v_j-v_j}_\infty\leq d,\quad
 |\widetilde\lambda_j-\widehat\lambda_j|\leq e_\lambda\,\widehat\lambda_j,\quad j\leq k.
\]
Then $\widetilde C=\sum_{j\leq k}\widetilde\lambda_j\widetilde v_j\widetilde v_j^\top$ satisfies
\[
\begin{aligned}
 \maxn{\widetilde C-C_k}\leq\sum_{j\leq k}\widehat\lambda_j
 \bigl\{&(1+e_\lambda)\,d\,(2\norm{v_j}_\infty+d)\\
 &+e_\lambda\norm{v_j}_\infty^2\bigr\}.
\end{aligned}
\]
\end{lemma}

The signs $s_j$ cancel in $\widetilde v_j\widetilde v_j^\top$, so only the relative signs within each vector matter. The second route starts from an orthonormal basis $W$ of an approximate leading subspace and estimates the covariance of the projected observations.

\begin{lemma}[Entrywise error in the projected covariance]\label{lem:proj}
Let $S$ be symmetric and let $P$ and $\widetilde P$ be orthogonal projectors. Write $e_i$ for the $i$th coordinate vector and $E=\widetilde P-P$. The largest Euclidean row norms of $P$ and $E$ are $\nu=\max_i\norm{Pe_i}_2$ and $\delta_{\rm row}=\max_i\norm{Ee_i}_2$, respectively, by symmetry. These are the two-to-infinity norms of $P$ and $E$ \citep{cape}. Then
\[
 \maxn{\widetilde PS\widetilde P-PSP}
 \leq\opn{S}\,\delta_{\rm row}\,\min\{2,\;2\nu+\delta_{\rm row}\}.
\]
The same bound holds with $\delta_{\rm row}$ replaced by any $\varepsilon\geq\opn E$.
\end{lemma}

The first term in the minimum uses only that projector rows have norm at most one. The second improves the bound when the leading directions are spread over the variables and each row changes little.

For the leading projector $P=V_kV_k^\top$, $PSP=C_k$. Given a $p\times k$ orthonormal basis $W$ with $\widetilde P=WW^\top$, the columns of $XW$ are the $k$ projected score series. Their sample covariance, also called the compression of $S$ to this basis, gives
\[
 G_W=\frac{(XW)^\top(XW)}{n}=W^\top SW,\qquad
 \widetilde C=WG_WW^\top .
\]
We call this the \emph{direct fit}. The scores need not be uncorrelated, so $G_W$ need not be diagonal. Replacing $W$ by $WO$ for orthogonal $O$ replaces $G_W$ by $O^\top G_WO$ and leaves $\widetilde C$ unchanged. Computing $G_W$ from $W$ and the data takes $O(Tpk+Tk^2)$ classical operations. An error of operator norm $u$ in $G_W$ changes each entry of the reconstruction by at most $\ell_W^2u$, where $\ell_W=\max_i\norm{W^\top e_i}_2\leq\nu+\delta_{\rm row}$. 

A complex basis uses conjugate transposes. Taking the real part for a real target contracts the maximum-entry and relative Frobenius errors. The real part of a rank-$k$ complex fit can, however, have rank up to $2k$. Proposition~\ref{prop:weighted-rates} assumes a real rank-$k$ common estimate. Appendices~A.2 and~A.3 of the supplement give the proofs.

To see where the tolerances come from, consider a sample eigenvalue of order $p$ and eigenvector coordinates bounded by a constant times $p^{-1/2}$. In each product $\widehat\lambda_j(v_j)_i(v_j)_\ell$, changing the coordinates by at most $d$ contributes an error of order $\sqrt p\,d+pd^2$. For the projector, $\nu=O(\sqrt{k/p})$, so the two terms from Lemma~\ref{lem:proj} are of orders $\sqrt{kp}\,\delta_{\rm row}$ and $p\,\delta_{\rm row}^2$. For example, setting $\delta_{\rm row}=b/\sqrt{kp}$ with $b=\bpT$ makes these terms of orders $b$ and $b^2/k$, respectively. The next result gives explicit constants.

\begin{corollary}[Accuracy of the common component]\label{rem:orders}
Let $b=\bpT=\sqrt{\log(p)/T}\leq 1$. Suppose the realised panel satisfies $\max_{j\leq k}\norm{v_j}_\infty\leq c_v/\sqrt p$ and $\opn S\leq c_\lambda p$. For the aligned vectors and eigenvalues of Lemma~\ref{lem:eigen}, take $d\leq c_db/\sqrt p$ and $e_\lambda\leq c_e b$. Then
\[
 \maxn{\widetilde C-C_k}\leq K_1 k b .
\]
For the leading projector $P$ in Lemma~\ref{lem:proj}, take $\delta_{\rm row}\leq c_P b/\sqrt{kp}$. Then
\[
 \maxn{\widetilde PS\widetilde P-C_k}\leq K_2 b .
\]
The constants are $K_1=c_\lambda\{(1+c_e)(2c_vc_d+c_d^2)+c_ec_v^2\}$ and $K_2=c_\lambda c_P(2c_v+c_P)$. In the second bound, $\opn{\widetilde P-P}\leq c_P b/\sqrt{kp}$ also suffices.
\end{corollary}

Substitution into the two lemmas proves the bounds. For fixed $k$, either route controls each entry at order $b$. In the second route $\ell_W^2\leq(c_v+c_P)^2 k/p$, so $u=O(bp/k)$ suffices for an estimated $G_W$. Without the assumed spread of the leading vectors, Lemma~\ref{lem:proj} still gives the coarser sufficient operator tolerance $O(b/p)$. Under the entrywise sample-covariance condition and the pervasive factor model in Section~2.4, the sample leading projector has maximum row norm $O_{\mathbb P}(p^{-1/2})$ for fixed $k$, and $\opn S=O_{\mathbb P}(p)$. The proof in Appendix~A.6 allows ties among the retained eigenvalues.

If an algorithm returns a complex basis in classical coordinates, Appendix~A.6 of the supplement gives a way to recover a real rank-$k$ projector at comparable operator accuracy.

An error concentrated in one series can change its covariances more than an equally large operator error spread over many series \citep{cape,fanwangzhong}. Section~\ref{sec:factor-sim} compares these two perturbations. If a particular algorithm could guarantee $\delta_{\rm row}\leq c_{\rm row}\sqrt{k/p}\,\opn{\widetilde P-P}$ with fixed $c_{\rm row}$, its sufficient operator tolerance would relax to $O(b/k)$ for the common component. A bound on operator error alone supplies only $\delta_{\rm row}\leq\opn{\widetilde P-P}$.

We call $S-\widetilde PS\widetilde P$ the \emph{subtractive residual}. The \emph{projected residual} is the sample covariance of the projected observations $X(I-\widetilde P)$. The two agree for the exact sample spectral projector. An approximate projector can leave the fitted and residual observations correlated (supplement, Appendix~A.1).

Write $Q=\widetilde P$ and $R_\perp=(I-Q)S(I-Q)$. The subtractive residual equals $R_\perp+K_\times$, where $K_\times=QS(I-Q)+(I-Q)SQ$ collects the cross terms. If thresholding changes each entry by at most $t_+$, adding and subtracting $R_\perp$ gives
\[
 \maxn{QSQ+\mathcal T_\tau(R_\perp)-S}
 \leq \maxn{K_\times}+t_+ .
\]
To bound the error relative to $\Sigma$, add $\maxn{S-\Sigma}$ to the right-hand side. The cross blocks may also change the diagonal scales and which off-diagonal entries thresholding retains.

Projection removes the fitted component on both sides of the covariance matrix. As a result, the first-order change in the projected residual depends on the smaller residual eigenvalues. Under the sampling assumptions of Proposition~\ref{prop:weighted-rates} and the stated projector tolerance, this change and the quadratic remainder together are $o_{\mathbb P}(b)$ entrywise (supplement, Appendix~A.1). Even a small change can move an entry across a hard threshold.

\noindent\textit{Refitting the loadings.} The preceding comparison keeps the common covariance $QSQ$ fixed. If the observations are available, we can instead keep the scores $XW$ fixed and estimate the $k$ loadings of each series by least squares. For scores of full column rank, let $P_{XW}$ project onto their span in $\R^T$. The fitted and residual covariances are
\begin{equation}\label{eq:refit}
\begin{aligned}
 C_{\rm LS}&=X^\top P_{XW}X/n=SWG_W^{-1}W^\top S,\\
 R_{\rm LS}&=X^\top(I-P_{XW})X/n=S-C_{\rm LS}.
\end{aligned}
\end{equation}
The fitted covariance is the Nystr\"om approximation of $S$ with test matrix $W$ \citep[Section~14.2]{martinssontropp}. The regression makes the residuals orthogonal to the scores in observation space. By contrast, $I-Q$ projects in the space of variables. For the exact leading subspace, both residuals equal $S-C_k$. With an approximate basis the regression gives a positive semidefinite raw residual and the two components sum to $S$. Thresholding retains the sample variances in the assembled estimate but can destroy positive definiteness.

The effect of refitting depends on the sample spectrum. Let $\theta<\pi/2$ be the largest principal angle between the span of $W$ and the leading sample subspace, so $\sin\theta=\opn{Q-P}$. Write $v_{\max}=\max_i S_{ii}$ and $r_\lambda=\widehat\lambda_{k+1}/\widehat\lambda_k$ with $\widehat\lambda_k>0$. Multiplication by $S^{1/2}$ scales the leading directions more strongly than the remaining ones. For the refit this gives
\begin{equation}\label{eq:refit-error}
 \maxn{C_{\rm LS}-C_k}\leq v_{\max}\sqrt{r_\lambda}\tan\theta .
\end{equation}
Appendix~A.1 of the supplement proves the bound. Under the sampling assumptions of Proposition~\ref{prop:weighted-rates}, $v_{\max}=O_{\mathbb P}(1)$ and $r_\lambda=O_{\mathbb P}(b+1/p)$. Thus $\tan\theta=O_{\mathbb P}(b/\sqrt{b+1/p})$ suffices for entrywise error $O_{\mathbb P}(b)$. When $1/p=O(b)$, as for $T\leq p$, the sufficient angular tolerance simplifies to $O_{\mathbb P}(\sqrt b)$. This gain in the error bound requires the products with the data in~\eqref{eq:refit}.

\subsection{What residual thresholding needs}

For the sample calculation the covariance pilot is $\widehat\Sigma_{\rm pilot}=S$ and the reference common component is $C=C_k$. The next result distinguishes the numerical error $\eta$ in the common component from the total error $g$ in the residual before thresholding.

\begin{proposition}[Residual stability]\label{prop:residual}
Let $\widehat\Sigma_{\rm pilot}$, $C$ and $\widetilde C$ be symmetric with $\maxn{\widetilde C-C}\leq\eta$. Write $R=\widehat\Sigma_{\rm pilot}-C$ and $\widetilde R=\widehat\Sigma_{\rm pilot}-\widetilde C$.
\begin{enumerate}
\item[(a)] If $\maxn{R-\Sigma_u}\leq\gamma_{\rm stat}$, then $\maxn{\widetilde R-\Sigma_u}\leq\gamma_{\rm stat}+\eta$. An additional entrywise error $\xi$ in the covariance pilot adds at most $\xi$ to this bound.
\item[(b)] Hard-threshold each off-diagonal entry of $\widetilde R$ at a symmetric threshold $t_{ij}\in[t_-,t_+]$, with $0<t_-\leq t_+$, and retain the diagonal. Denote the result by $D$. Suppose $\maxn{\widetilde R-\Sigma_u}\leq g\leq t_-/2$ and $\max_i\sum_j|\sigma_{u,ij}|^q\leq m_p$, $0\leq q<1$, where $|z|^0$ counts nonzero entries. Then
\[
 \opn{D-\Sigma_u}\leq H_u,\qquad
 H_u=m_p(t_++g)^{1-q}+g.
\]
If $H_u<d_*=\lambda_{\min}(\Sigma_u)$, then $D$ is positive definite and
$\opn{D^{-1}-\Sigma_u^{-1}}\leq H_u/\{d_*(d_*-H_u)\}$.
\item[(c)] If an off-diagonal rule changes entry $(i,j)$ of $\widetilde R$ by at most $t_{ij}\leq t_+$ and keeps its diagonal, adding back $\widetilde C$ gives a matrix within $t_+$ of the covariance pilot in maximum entry, for any $\widetilde C$.
\end{enumerate}
\end{proposition}

The margin $g\leq t_-/2$ has a simple role. For a retained off-diagonal entry the true magnitude is at least $t_{ij}-g\geq t_{ij}/2$. For a deleted entry it is at most $t_{ij}+g\leq 3t_{ij}/2$. Row sparsity then bounds the sum of the errors in each row, which bounds their operator norm. In part~(c) the common component cancels, since $\widetilde C+\widetilde R=\widehat\Sigma_{\rm pilot}$. Only the change due to thresholding remains. This gives a portfolio guarantee even when the margin fails.

For a common hard threshold $t$ and an error at most $t/2$, part~(b) gives $m_p(3t/2)^{1-q}+t/2$. Entry-specific thresholds obey the same argument on each realised panel. In particular, if the population residual variances lie in $[d_-,d_+]$ and $g<d_-$, the correlation-scaled rule $t_{ij}=\tau(\widetilde R_{ii}\widetilde R_{jj})^{1/2}$ admits the bounds
\[
 t_-=\tau(d_--g),\qquad t_+=\tau(d_++g).
\]
Consequently $g\leq \tau d_-/(2+\tau)$ suffices for the margin in part~(b). Using half the actual minimum off-diagonal threshold can give a less conservative check. In a simulation with known $\Sigma_u$ we can compare this threshold directly with the measured $g$. For the product-variance rule $t_{ij}=c_\tau\sqrt{\widehat\theta_{ij}}\,\wpT$, the extra estimates $\widehat\theta_{ij}$ depend on residual products and require their own concentration analysis \citep{cai,poet}.

For the sample pilot, the statistical error before thresholding decomposes as
\[
 S-C_k-\Sigma_u=(S-\Sigma)-(C_k-C_\Sigma)-(C_\Sigma-C_f).
\]
Under the conditions of Section~2.4, the first two terms have maximum-entry order $O_{\mathbb P}(\bpT)$ and the last has order $O(p^{-1/2})$. An approximation to $C_k$ with $\eta=O_{\mathbb P}(\bpT)$ and an entrywise covariance-pilot error of the same order thus give a residual pilot within $O_{\mathbb P}(\wpT)$ of $\Sigma_u$.

The published proof of Theorem~2.1 of \citet[Appendix, p.~1409]{elliptical} uses precisely this residual control to derive equation~(2.6). With the correlation-scaled rule in their equation~(2.5), their sparsity and conditioning assumptions, and thresholds calibrated to dominate the combined error at the stated confidence, the thresholded residual has maximum-entry error $O_{\mathbb P}(\wpT)$. Its spectral and inverse errors are $O_{\mathbb P}(m_p\wpT^{1-q})$ when this rate tends to zero. Adding the common component also gives the maximum-entry rate for the assembled covariance. This argument uses entrywise accuracy of the reconstructed common covariance in the original coordinates. It applies even when individual eigenvectors are poorly determined. Part~(b) gives an explicit finite-sample bound for hard thresholding with $0\leq q<1$ \citep{bickellevina,rothman}. At $q=1$ the rate expression contains $m_p$ alone and cannot tend to zero when residual variances are bounded below.

For $\Sigma_u=I$, an error of size $v>0$ with the same sign in every off-diagonal entry and zero diagonal error yields zero spectral error after a common threshold $t>v$, and error $(p-1)v$ if $t\leq v$. The margin in part~(b) failed at the default threshold on all 300 bounded-loading panels, even with the exact $C_k$. Yet all 300 assembled exact POET estimates passed the eigenvalue test. The margin is sufficient for the error bound, and its failure does not establish indefiniteness. Using the known $\Sigma_u$, the smallest threshold multiplier that meets the margin is $2g/t_{\min}(1)$, where $t_{\min}(1)$ is the smallest off-diagonal threshold at unit multiplier and $g$ is the measured residual error. This multiplier ranged from 3.32 to 5.67 (median 3.99). At each panel's minimum, every off-diagonal entry was discarded. A fixed multiplier of four produced the same diagonal residuals on all panels, although the margin held on only 157. Thus part~(b) bounds the residual error at the panel-specific threshold and gives no bound at the default used for POET in these experiments. Section~\ref{sec:portfolio} examines what those discarded entries contribute to portfolio variance.

Proposition~\ref{prop:residual} holds for each realised input. When a computational tolerance is met only with probability $1-\delta_{\mathrm{alg}}$, the conclusions hold on the intersection of that event with the event on which the classical pilot bounds hold. Letting $\delta_{\mathrm{alg}}\to0$ along the sequence, with a union bound over the $k$ vectors, is one sufficient way to transfer an asymptotic $O_{\mathbb P}$ statement. A finite-sample comparison at fixed confidence should report that confidence explicitly.

\subsection{Tolerances at the statistical scale}

Table~\ref{tab:tolerance} gives sufficient numerical tolerances and the statistical assumptions for each output. For a numerical comparison, we use the targets $d_v=c_d b/\sqrt p$ for sign-aligned eigenvector coordinates, $e_\lambda=c_e b$ for relative eigenvalue error, $\varepsilon_P=c_P b/\sqrt{kp}$ for the projector, and $\xi=c_G b$ for the covariance pilot in specified covariance units. The projector target here is for direct compression. Equation~\eqref{eq:refit-error} gives a separate target for regression. At $p=500$ and $T=252$, $b=0.157$ and $b/\sqrt p=0.0070$. Setting the multipliers to one fixes an illustrative precision. For example, with exact eigenvalues in the pervasive design, Lemma~\ref{lem:eigen} at $c_d=1$ gives a median upper bound of $7.84b$ on the common-entry error. Solving the bound for a target of $b$ gives a median admissible multiplier of $0.132$ on those same panels. The table specifies rates up to constants, and the multiplier $0.132$ calibrates a deterministic entrywise bound. Sections~\ref{sec:factor-sim} and~7.3 examine the resulting changes in relative Frobenius loss and portfolio choice.

An accurate common covariance alone cannot guarantee an accurate inverse. We also need the thresholded residual to be accurate in operator norm. The next result isolates the effect of numerical approximation on the rates in \citet[Theorem~3]{poet}. It does not require us to identify separate directions within a tied block.

\begin{proposition}[Rates from a reconstructed common covariance]\label{prop:weighted-rates}
Let $\Sigma=C_f+\Sigma_u$, with $C_f$ real positive semidefinite of fixed rank $k$, its positive eigenvalues of order $p$, and its diagonal entries bounded. Suppose the eigenvalues of $\Sigma_u$ lie in a fixed positive bounded interval, $\maxn{S-\Sigma}=O_{\mathbb P}(b)$, and $b=\bpT\to0$. Let $\widetilde C$ be a real positive semidefinite rank-$k$ estimate with probability tending to one and $\maxn{\widetilde C-C_k}=O_{\mathbb P}(b)$. Suppose the calibrated symmetric residual estimate $D$ attains $\opn{D-\Sigma_u}=O_{\mathbb P}(a_p)$, where $a_p=m_p\wpT^{1-q}=o(1)$ and $0\leq q<1$, with $m_p$ the row sparsity bound in Section~2.4. Then $M=D+\widetilde C$ is positive definite with probability tending to one and
\[
\begin{aligned}
 \opn{M^{-1}-\Sigma^{-1}}&=O_{\mathbb P}(a_p),\\
 \norm{M-\Sigma}_\Sigma
   &=O_{\mathbb P}\!\left(a_p+\frac{\sqrt p\,\log p}{T}\right).
\end{aligned}
\]
The relative Frobenius bound gives consistency when $\sqrt p\log(p)/T\to0$.
\end{proposition}

The sample-to-population bound in Section~2.4 yields $\maxn{\widetilde C-C_f}=O_{\mathbb P}(\wpT)$. The inverse calculation uses the exact ranks of the two common matrices, and the whitened loss uses their low-rank structure and the population eigenspace. Appendix~A.6 of the supplement gives the proof. Proposition~\ref{prop:residual}(b) gives one way to verify the residual premise when its threshold margin holds with probability tending to one and $t_+=O_{\mathbb P}(\wpT)$. The threshold calibration must be checked separately from the numerical tolerance.

\begin{table*}[t]
\caption{What a sufficient tolerance preserves. Here $k$ is fixed and $b=\bpT$. For direct compression take $\nu=O(\sqrt{k/p})$ and $\opn S=O(p)$.}\label{tab:tolerance}
\small
\begin{tabularx}{\textwidth}{@{}P{3.15cm}P{5.0cm}Y@{}}
\toprule
Output used & Accuracy supplied & Statistical conclusion and conditions \\
\midrule
Covariance, sign-aligned eigenvectors and eigenvalues &
Entrywise $O(b)$ for covariance, $O(b/\sqrt p)$ per aligned coordinate and $O(b)$ relative eigenvalue error. &
If the exact sample pilots satisfy~\eqref{eq:poet-pilots} with separated, aligned directions, the numerical errors preserve their rates. Theorem~2.1 of \citet{elliptical} then applies under its model, sparsity and threshold conditions. \\
Direct compression of the covariance &
$\delta_{\rm row}=O(b/\sqrt{kp})$ is sufficient. Operator error of that order suffices too. Compression adds at most $\ell_W^2u$ per entry. &
Common entries are within $O(b)$ of $C_k$ if $\ell_W^2u=O(b)$. Proposition~\ref{prop:weighted-rates} transfers the full-inverse and relative Frobenius rates under its sampling, rank, positivity and residual conditions. Ties within the leading block are permitted. \\
Least-squares refit on scores $XW$ &
Full-rank scores and $v_{\max}\sqrt{r_\lambda}\tan\theta=O(b)$, using the observed $X$. &
Equation~\eqref{eq:refit-error} controls the common entries. The same rates follow under Proposition~\ref{prop:weighted-rates}. The raw residual is positive semidefinite. Its thresholded version still needs calibration. \\
Individual spectral pilots from a subspace &
The direct compression tolerance in operator norm, a real basis, an accurate real symmetric compression and empirical internal gaps of order $p$. &
Rayleigh--Ritz diagonalises $G_W$ and maps each eigenvector $z$ back to $Wz$. This recovers the individual spectral pilots under the conditions in Appendix~A.4. The first row also requires the covariance pilot and residual step. \\
Thresholded residual and its inverse &
Combined maximum-entry error $g\leq t_-/2$ for hard thresholds $t_{ij}\in[t_-,t_+]$. Correlation scales use the residual diagonal. &
Proposition~\ref{prop:residual}(b) gives $H_u=m_p(t_++g)^{1-q}+g$. A smallest residual eigenvalue above $H_u$ yields inverse control. The realised margin failed in the illustrated panels. The asymptotic residual rates under calibrated thresholds are given in equation~(2.6) of \citet{elliptical}. \\
Assembled estimate for bounded-exposure portfolios &
Maximum-entry error $e$ against $\Sigma$. Proposition~\ref{prop:residual}(c) bounds the change from the covariance pilot by $t_+$. &
Population excess variance is at most $2G^2e$ over $\norm w_1\leq G$. The covariance pilot alone satisfies this bound. Table~\ref{tab:decisions} evaluates the portfolios actually selected. \\
\bottomrule
\end{tabularx}
\end{table*}

For $\rho=S/\trS$ with known trace $\trS$, a relative eigenvalue tolerance $e_\lambda$ corresponds to an absolute tolerance $e_\lambda\widehat\lambda_j/\trS$ on the $j$th eigenvalue of $\rho$, so a uniform normalised eigenvalue error should be at most of order $\bpT\widehat\lambda_k/\trS$. If the pilot trace is estimated, equation~\eqref{eq:cov-scale} shows the extra scale term. For singular values of $X$, the relative tolerance $b$ on $\widehat\lambda_j=\sigma_j^2/n$ holds when the absolute singular-value error is at most $(\sqrt{1+b}-1)\sigma_j$. The larger value $b\sigma_j/2$ is only a first-order approximation. A positive relative error of $b/2$ in $\sigma_j$ gives relative eigenvalue error $b+b^2/4$.

Both direct compression and regression can meet the common-covariance condition of Proposition~\ref{prop:weighted-rates}. For either fit, subtraction gives a raw residual whose numerical error equals that of the common covariance in maximum entry. Proposition~\ref{prop:residual}(b) supplies one sufficient threshold condition. The deterministic bounds hold for either ordering of $p$ and $T$.

For individual directions, an aligned Euclidean error of $b/\sqrt p$ suffices for the coordinate tolerance. With gaps proportional to $p$ among the retained sample eigenvalues, the same coordinate accuracy can be obtained by diagonalising a sufficiently accurate compression on a well-estimated subspace (supplement, Appendix~A.4). Two distinct eigenvalues can both grow proportionally to $p$ while staying a fixed distance apart. Their directions can then be much harder to estimate than their span. For the common covariance we can use the span with its compression or refit on the scores. The choice changes the computational comparison.

\section{Resource comparisons at statistical tolerances}\label{sec:evidence}

\subsection{Costs and classical baselines}

We compare methods on the same realised panel for a common output, error norm, numerical tolerance and confidence level. For a matrix or vector the guarantee should hold jointly over its entries. We count data preparation and updates, coherent calls, repetitions, readout and classical postprocessing. When access models or success guarantees differ, we report the bounds in their original units and identify the additional work required.

Randomised SVD approximates a leading subspace directly \citep{halko}. If a quantum method is given a data structure for preparing amplitude states, the classical comparison should also allow sampling proportional to squared entry magnitudes where the same structure supports it. \citet{tang} and \citet{chia} use such access for classical low-rank approximation. The matrix-entry oracle of \citet{chen} defines a different comparison. For a low-rank-plus-sparse covariance already in hand, iterative methods can apply its inverse to a vector without materialising a dense inverse.

For a fixed portfolio, the classical reference is a scan of the portfolio returns. For spectral factors it is a block iteration or an exact calculation from the $T\times T$ Gram matrix of inner products between dates. For a full covariance it is an optimised Gram product. For a sparse list of large covariances, \citet{shwartznadler} give a faster classical alternative to evaluating every pair. Their tree algorithm uses a fixed detection threshold and assumes that in each row of the \emph{sample} covariance the entries below that threshold have sufficiently small combined Euclidean norm. Standardising the sample residual converts a correlation-scaled threshold into the fixed cutoff used by this algorithm. In the band design the row-norm condition failed on all 300 panels at both threshold multipliers $c_\tau=1$ and $1.5$. Many small empirical correlations can have a large combined norm even when the population residual covariance is sparse. Appendix~C of the supplement reports the row norms. Actual screening times remain an empirical question.

To compare implementations we also fix the observation window, centring, factor count, threshold rule, shrinkage and treatment of small eigenvalues. Allowing each method to choose its estimator under a fixed budget addresses a different question, since any gain may then reflect statistical regularisation as well as computation.

\subsection{One covariance entry and one portfolio variance}\label{sec:scalar}

Suppose both methods receive the same centred panel and the same uniform row-sampling distribution. For fixed $(i,j)$ let $z_t=(T/n)x_{ti}x_{tj}$ with $|z_t|\leq B$ and $B>0$. The exact target is $S_{ij}=T^{-1}\sum_t z_t$. With independent row-index draws, the classical mean of $N_{\mathrm{MC}}$ samples has error at most $\varepsilon$ with failure probability at most $\delta$ for $N_{\mathrm{MC}}\geq 2B^2\log(2/\delta)/\varepsilon^2$ by Hoeffding's inequality. The exact classical baseline scans the two columns in $O(T)$ operations.

For the quantum calculation, prepare a uniform superposition of rows and compute $z_t$ reversibly. Conditional on row $t$, rotate an auxiliary qubit so that its marked outcome has probability $q_t=(z_t+B)/(2B)$ and amplitude $\sqrt{q_t}$. Averaging over rows gives marked probability $a=(S_{ij}+B)/(2B)$. Thus an error $\varepsilon/(2B)$ in $a$ suffices for an error $\varepsilon$ in $S_{ij}$. Amplitude estimation and confidence amplification use $O((B/\varepsilon)\log(1/\delta))$ evaluations of the marking function, each accompanied by one application of the preparation circuit and of its inverse \citep[Theorem~12]{brassard}. These counts exclude the cost of building and updating the coherent representation. A coherent evaluation and a classical draw have different costs.

For an independent panel with a finite variance for the centred product, its statistical standard error has order $\operatorname{sd}(z)/\sqrt T$. Conditional on the realised panel, the same expression using the empirical standard deviation gives a useful numerical tolerance. At that tolerance, classical independent row sampling has standard error of this size after $T$ draws, and an exact scan has zero numerical error. A variance-sensitive quantum mean estimator with a reversible summand circuit uses $O(\sqrt T)$ circuit calls at constant confidence when the empirical variance of the row product is of the same order as its population variance \citep[Theorem~1.1]{kothari}. An unknown scale must be estimated or bounded to prescribe a numerical tolerance. This calculation is for one entry. Uniform control over many entries also requires simultaneous confidence.

At $B=1$, $\varepsilon=0.01$ and $95\%$ confidence, the sufficient count is $632$ evaluations per run and $4{,}424$ over seven runs, against an exact scan of $4{,}096$ rows in the example in Appendix~C.5 of the supplement.

For the variance of a fixed portfolio, the same panel admits two computations. With $\bar w=w/\norm{w}_2$ and $\pi_w=\bar w^\top\rho\bar w$, equation~\eqref{eq:rho} gives
\begin{equation}\label{eq:riskstate}
 w^\top S w=\frac{\norm{Xw}_2^2}{n}=\trS\,\norm{w}_2^2\,\pi_w .
\end{equation}
The direct calculation uses $T$ portfolio-return inner products. For the second, measuring independent copies of $\rho$ against the unit vector $\bar w$ gives Bernoulli trials with probability $\pi_w$. Amplitude estimation in~\eqref{eq:ae} requires coherent preparation of a purification of $\rho$, its inverse, and a marking operation for $\bar w$. An absolute tolerance $\varepsilon$ on variance translates to $\varepsilon/(\trS\norm w_2^2)$ on $\pi_w$. With unit sample variances $\trS=p$, so the divisor $\trS\norm w_2^2$ is one at $w_i=1/p$ and $p$ for a single holding.

For relative error $r$ in a positive variance, the probability tolerance is $r\pi_w$. At this tolerance the first term of~\eqref{eq:ae} yields an evaluation count of order
\[ r^{-1}\sqrt{(1-\pi_w)/\pi_w}. \] Take $r=\sqrt{2/n}$, the coefficient of variation of a sample variance under independent normal returns. The leading count then scales as $\sqrt{T(1-\pi_w)/\pi_w}$. It grows as $\sqrt T$ for fixed $0<\pi_w<1$ and as $\sqrt{Tp}$ for $\pi_w\asymp1/p$. The latter regime occurs when the unit portfolio direction has order-one variance and $\tr S$ is of order $p$.

At $T=252$, including the $N^{-2}$ term in~\eqref{eq:ae} gives $111$ marking evaluations per run at $\pi_w=0.3$ and $1{,}607$ at $\pi_w=1/500$. Taking the median of seven independent estimates raises confidence to at least $95\%$, with totals of $777$ and $11{,}249$. At the second overlap in Example~\ref{ex:three}, $\pi_w=0.10$, the counts are $217$ and $1{,}519$. Even with the same leading eigenpair, these two covariances give different measurement costs for this portfolio. At all three overlaps the exact calculation uses $252$ portfolio-return inner products. A marking evaluation also uses coherent state preparation, so these counts alone give no timing comparison. The examples condition on the indicated overlap. An implementation must supply a lower bound or use an adaptive schedule. Dependence in returns changes the sampling tolerance, and repeated portfolios amortise preparation only while the panel stays fixed.

A second route samples squared portfolio returns. Let a reversible circuit draw a uniform row index $I$ and compute $Y=y_I^2$, where $y_t=x_t^\top w$. Suppose $\mu_Y=\mathbb E_I Y>0$. The empirical kurtosis, without subtracting three, is
\begin{equation}\label{eq:kurt}
 \widehat\kappa_w=
 \frac{T^{-1}\sum_t y_t^4}{(T^{-1}\sum_t y_t^2)^2}.
\end{equation}
Then $w^\top Sw=(T/n)\mu_Y$ and $\operatorname{Var}_I(Y)/\mu_Y^2=\widehat\kappa_w-1$, so the coefficient of variation of $Y$ over rows is $\sqrt{\widehat\kappa_w-1}$. Independent classical sampling has relative standard error $\sqrt{(\widehat\kappa_w-1)/M}$ after $M$ rows. Given an upper bound on this coefficient to choose a budget, Theorem~1.1 of \citet{kothari} gives relative error $r$ at constant confidence using $O(1+\sqrt{\widehat\kappa_w-1}/r)$ coherent calls.

When the moments are unknown but $0\leq Y\leq B_w$ for a known envelope, Theorem~1.4 of \citet{kothari}, applied to $Y/B_w$, adapts the budget. For $0<r<1$, with probability at least $2/3$ the relative error is at most $r$ and the algorithm uses
\begin{equation}\label{eq:adaptive}
 O\!\left(\max\!\left\{\frac{\sqrt{\widehat\kappa_w-1}}{r},
                         \sqrt{\frac{B_w}{r\mu_Y}}\right\}\right)
\end{equation}
coherent calls. By Cauchy--Schwarz one may use
\[ B_w=\norm w_2^2\max_t\norm{x_t}_2^2, \]
which requires a scan if the row norms are unavailable. At the Gaussian tolerance $r=\sqrt{2/n}$, bounded kurtosis gives order $\sqrt T$ calls for the prescribed budget and also for the adaptive budget if $B_w/\mu_Y=O(\sqrt T)$. By contrast, the centred series $(1,-1,0,\ldots,0)$ has kurtosis $T/2$, making the first term of~\eqref{eq:adaptive} order $T$ at that tolerance. Each call has to compute a squared return reversibly. Under independent sampling with population kurtosis $\kappa_w>1$, the asymptotic one-standard-error relative tolerance is $\sqrt{(\kappa_w-1)/T}$. Section~\ref{sec:depend} discusses serial dependence.

\subsection{Spectral factors}\label{sec:spectral}

Set $d_v=c_d b/\sqrt p$ with $0<c_d\leq1$. Under coherent access to $X$, Corollary~13 of \citet{bellante} gives running time $\widetilde O(H_Xkp/(c_d^2 b^2))$ for sign-aligned eigenvector coordinates. The two singular-vector bounds in Appendix~C.1 share the factor
\[ H_X=\frac{\opn{X}\mu(X)}{\vartheta\sqrt{\pi_\vartheta}\,\Delta_\sigma}, \]
where $\mu(X)$ is the normalisation associated with the data encoding, $\vartheta$ is the singular-value cutoff, $\pi_\vartheta$ is the fraction of squared Frobenius norm above that cutoff, and $\Delta_\sigma$ is the absolute singular-value resolution. Appendix~C.3 gives the formula for $\mu(X)$ and shows that $\opn X\leq\mu(X)\leq\norm X_F$. For pervasive retained factors with comparable leading singular values, a comparable cutoff, nonvanishing retained weight and $\tr S\asymp p$, the relative eigenvalue tolerance permits $\Delta_\sigma$ of order $c_e b\sigma_k$. Recovery of individual vectors also calls for a resolution finer than their singular-value separations and sufficient to apply the cutoff. With $\Delta_\sigma\asymp c_e b\sigma_k$ satisfying these conditions, $H_X\asymp1/(c_e b)$ and the bound has factor $kp/(c_d^2c_e b^3)$ before logarithms. A smaller gap can require finer resolution and a larger multiplier. For example, an absolute error at most a fixed fraction below one half of the smallest separation between a retained singular value and another singular value keeps the corresponding error intervals disjoint. With controlled preparation of each individual eigenstate and its inverse, the tomography guarantee of \citet{vanapeldoorn} uses $\widetilde O(kp/(c_d b))$ calls. A procedure from observations must also prepare those eigenstates, estimate the associated eigenvalues and write the classical vectors.

For a leading subspace, \citet[Corollary~4.3]{chen} assume coherent sparse-entry access to a Hermitian matrix of operator norm at most one, with a known boundary gap. For $S/\opn S$, write $\gamma=(\widehat\lambda_k-\widehat\lambda_{k+1})/\widehat\lambda_1$. Allowing $p$ nonzero entries per row, the leading precision term for projector error $\varepsilon$ is, up to logarithms,
\[
 \left\{\frac{kp^{3/2}}{\gamma\varepsilon}\right\}^{1+o(1)} .
\]
For direct compression, substituting $\varepsilon=c_P b/\sqrt{kp}$ gives $k^{3/2}p^2/(\gamma c_P b)$ inside the power. For regression, if $v_{\max}$ is bounded and $r_\lambda=O(b)$, a tolerance of order $\sqrt b$ gives a base of order $kp^{3/2}/(\gamma\sqrt b)$. Both comparisons target $O(b)$ entrywise error in the common covariance. Appendix~C.4 gives the finite-panel tolerance, the other cost terms and the conversion for a complex basis. Constructing entry access to the normalised covariance and using the returned basis are separate costs.

A classical algorithm can use the same tolerance. Block iteration orthonormalises $X^\top(XW)/n$ at each update. With full initial overlap, let $t_0$ be the tangent of the largest starting angle. After $m$ updates in exact arithmetic, $\tan\theta_m\leq t_0r_\lambda^m$, with $r_\lambda<1$. An independent Gaussian start gives finite $t_0$ almost surely. By~\eqref{eq:refit-error}, refitting then gives maximum-entry error at most $v_{\max}t_0r_\lambda^{m+1/2}$. Thus the eigenvalue ratio controls convergence, whereas the normalised gap $\gamma$ enters the quantum bound. Appendix~C.2 gives the starting-angle bound. Recovering individual directions by Rayleigh--Ritz additionally requires internal gaps and accurate compression.

\subsection{All covariance entries}\label{sec:all-covariances}

One approach estimates all row-product means together (Section~\ref{sec:moment-methods}). At maximum-entry tolerance $b$ and failure probability $0.05$, inserting the observed variability of those products in the bound of \citet{mean} gives a median precision parameter $N=1.03\times10^5$ in the 100 pervasive panels of the band design. The theorem uses $\widetilde O(N)$ vector-oracle queries and experiments. An exact Gram product uses all $252$ rows. The reported sufficient oracle budget gives no certified saving over the exact calculation. Vector-oracle calls and classical row processing have different implementation costs.

For $S=X^\top X/n$, let $\bar S=|X|^\top|X|/n$ be the Gram matrix of entrywise absolute values, and let $\norm{\cdot}_{1,1}$ denote the sum of absolute entries, so that $\norm{\bar S}_{1,1}=\sum_t\norm{x_t}_1^2/n$. For a classical output with maximum-entry error at most $\varepsilon$, \citet[Theorems~8--9]{apers} give a randomised algorithm in the RAM model with time of order $\maxn{\bar S}\norm{\bar S}_{1,1}/\varepsilon^2$ and a quantum algorithm with QRAM with time of order $\norm{\bar S}_{1,1}/\varepsilon$. Both hold with high probability for all entries simultaneously, up to logarithmic factors, after classical preprocessing near-linear in the input size. By the Cauchy--Schwarz inequality, $\maxn{\bar S}\leq\max_iS_{ii}$ and $\norm{\bar S}_{1,1}\leq p\,\tr S$. In units with unit sample variances, that is, for a correlation matrix, these are at most $1$ and $p^2$. In the original units they scale with the largest sample variance, and the tolerance has to be stated on the same scale. At the tolerance $\varepsilon$ of order $\bpT$ the two bounds are then at most of order $p^2T/\log p$ and $p^2\sqrt{T/\log p}$, against $p^2T$ for the direct computation.

Write $D_S=\operatorname{Diag}(\sqrt{S_{ii}})$ and $Z=XD_S^{-1}$ for columns with positive sample variances. Then $R_{\rm corr}=Z^\top Z/n$ is the sample correlation matrix and $L=\norm{|Z|^\top|Z|/n}_{1,1}=n^{-1}\sum_t\norm{Z_{t,\cdot}}_1^2$. If $\bar a=(Tp)^{-1}\sum_{t,i}|Z_{ti}|$, Jensen's and Cauchy--Schwarz inequalities give
\[
  \frac{T}{n}\bar a^2\leq \frac{L}{p^2}\leq 1.
\]
The medians of $L/p^2$ on the 100 bounded-loading panels at each strength $s=1,0.75,0.5$ were $0.683$, $0.648$ and $0.640$, respectively. These values are about two-thirds of the unit-variance upper bound. In correlation units at error $c_G b$, the generic quantum bound is at most of order $p^2\sqrt{T/\log p}/c_G$ after preprocessing and before logarithmic factors. On either fixed scale, tightening the error target by a factor of four multiplies the quantum precision term by four and the randomised classical term by sixteen.

Let $v_{\max}=\max_i S_{ii}$. With exact sample scales, $\widetilde S=D_S\widetilde R_{\rm corr} D_S$ gives
\[
  \maxn{\widetilde S-S}\leq v_{\max}\maxn{\widetilde R_{\rm corr}-R_{\rm corr}}.
\]
Thus $c_G b/v_{\max}$ is a sufficient correlation tolerance for raw covariance error at most $c_G b$. Computing the scales takes $O(Tp)$ operations and can be combined with centring. Alternatively, the bounds can be applied directly to the absolute-data Gram product in raw units. For example, at $p=500$, $T=252$ and $c_G=0.25$, the raw covariance tolerance is $0.03926$. At the median $v_{\max}=6.302$ in the pervasive design, the corresponding correlation tolerance is approximately $0.00623$. Each panel requires its own scale.

A symmetric Gram estimate within $O_{\mathbb P}(b)$ of $S$ entrywise also supplies a route to the common covariance. Under the sampling conditions of Proposition~\ref{prop:weighted-rates}, both matrices are within $O_{\mathbb P}(b)$ of $\Sigma$ entrywise. The perturbation argument in Appendix~A.6 of the supplement places both rank-$k$ spectral components within $O_{\mathbb P}(b)$ of $C_\Sigma$ in the same norm. Here one retains the largest algebraic eigenvalues. Computing that component still has a cost, and the residual estimate still needs calibration.

For $T\leq p$ an exact classical comparison follows by partitioning the columns of $X$ into $\lceil p/T\rceil$ blocks, padding the final block with zeros. Each cross product of two blocks is a square matrix product. For an admissible square-multiplication exponent $\omega_{\rm mult}<2.372$ \citep{fastmm}, the arithmetic cost is
\[
 O\bigl(\lceil p/T\rceil^2 T^{\omega_{\rm mult}}\bigr)
 =O(p^2T^{\omega_{\rm mult}-2}).
\] The exponent of $T$ is below $0.372$, compared with $1/2$ in the generic quantum expression before logarithms. The fastest exponent uses algorithms with impractical constants at these dimensions \citep[Section~4]{apers}. Strassen multiplication gives exponent $\log_2 7-2\simeq0.807$ in this blocking scheme. For these panels a practical exact baseline is an optimised routine for the symmetric Gram product (such as \textsc{syrk} in BLAS). The actual $L$, panel dimensions, preprocessing cost and multiplication implementation determine which comparison is relevant. Table~\ref{tab:matched} reports the baselines for each output.

\begin{table*}[t]
\caption{Resources by output from a classical panel. Table~\ref{tab:tolerance} gives the matrix tolerances. Bounds omit logarithms unless displayed. Classical operation counts and coherent calls have different units.}\label{tab:matched}
\footnotesize
\begin{tabularx}{\textwidth}{@{}P{2.5cm}P{4.0cm}YY@{}}
\toprule
Output & Classical reference & Quantum computation after access is available & Costs from observations to output \\
\midrule
Fixed portfolio variance, relative tolerance $r$ &
$T$ portfolio-return dot products, $O(T\,\mathrm{nnz}(w))$. Indexed sampling has relative standard error $\sqrt{(\widehat\kappa_w-1)/M}$. &
Coherent amplitude estimation uses~\eqref{eq:ae} at error $r\pi_w$. For a bounded reversible row circuit, the adaptive budget~\eqref{eq:adaptive} depends on the empirical kurtosis and $B_w/\mu_Y$. &
Build the purification and mark the weight state, or obtain a valid envelope and compute each squared return reversibly. Include the cost of obtaining the scale, precision and confidence, and of updating the panel. \\
Individual principal directions, coordinate error $c_d b/\sqrt p$ &
Block iteration and Rayleigh--Ritz, about $mTpk$ operations plus diagonalisation within the block and recovery of $p$-dimensional vectors, under internal gaps. Exact dual Gram is an alternative. &
Coherent $X$ gives $\widetilde O(H_Xkp/(c_d^2b^2))$ time when $\Delta_\sigma$ resolves the cutoff and separates each retained singular direction. Eigenvalue recovery also requires relative accuracy $c_e b$. Controlled eigenstate preparation and its inverse give $\widetilde O(kp/(c_db))$ calls. &
Build access to $X$, or construct each controlled preparation and inverse. Resolve directions, estimate eigenvalues and write $pk$ entries. \\
Common covariance, entry error $O(b)$ &
Block iteration costs $O(Tpk+pk^2)$ per update. Refitting after $m$ updates gives entry error at most $v_{\max}t_0r_\lambda^{m+1/2}$. &
Dense entry access gives the term $\{kp^{3/2}/(\gamma\varepsilon)\}^{1+o(1)}$. Direct compression uses $\varepsilon=c_P b/\sqrt{kp}$. Regression permits order $\sqrt b$ for bounded $v_{\max}$ and $r_\lambda=O(b)$. &
Supply entries of $S/\opn S$, gap and scale. Given $W$ and $X$, compression or refitting costs $O(Tpk+Tk^2)$. Forming a dense component adds $O(p^2k)$. \\
All standardised covariance entries, max error $c_G b$ &
An optimised dense Gram product costs $O(Tp^2)$ operations. Theoretical fast blocking for $T\leq p$. Randomised product of order $\widetilde O(L/(c_G b)^2)$ with unit variances. &
After near-linear classical preprocessing, QRAM product time $\widetilde O(L/(c_G b))$, where $L=\norm{|Z|^\top|Z|/n}_{1,1}\leq p^2$ for standardised columns. &
Both approximate methods require preprocessing. Include requested output, coordinatewise thresholding, any product-variance scales, and rolling updates. \\
\bottomrule
\end{tabularx}
\end{table*}

\subsection{Costs for a complete calculation}

A fresh panel of $500$ series over $252$ dates has $126{,}000$ entries. Centring costs $O(Tp)$ operations. A coherent implementation also needs an access structure for the centred observations or the required matrix entries. Each classical block update costs $O(Tpk+pk^2)$. Given an explicit basis from either algorithm, direct compression forms the covariance of $XW$. For regression, take a thin QR factorisation $XW=U_X R_X$ and compute $X^\top U_X/\sqrt n$. Its product with its transpose is $C_{\rm LS}$. This avoids inverting $G_W$. Both procedures cost $O(Tpk+Tk^2)$ before dense assembly, but the refit includes a second multiplication involving the data. Previously computed products may be reusable. Forming a dense common component costs $O(p^2k)$, and the direct Gram product for the covariance pilot costs $O(Tp^2)$. The Gram product supplies all entries used in residual subtraction.

To quantify the effect of replacing only the spectral step, assign unit coefficients to the two terms $mTpk$ and $Tp^2$ in an unsymmetrised operation model. With $m=k=3$, the terms are $1{,}134{,}000$ and $63{,}000{,}000$, respectively. Even setting the first term to zero changes the cost in this model by a factor of only $1+mk/p=1.018$, a $1.77\%$ reduction. This calculation excludes compression or refitting. The fraction changes if the final fit allows fewer updates. An optimised symmetric Gram product exploits symmetry, and actual timings depend on kernel constants, access costs and the other stages.

The residual diagonal determines the correlation-scaled thresholds. Product-variance thresholds also need the moments of residual products. At fixed $k$ within a training fold, candidates that differ only in the threshold can share the input access, common component, residual pilot and threshold scales. Thresholding, feasibility checks and validation loss must be evaluated for the candidates, and a new fit may require a new panel. Dense output contains $p(p+1)/2=125{,}250$ distinct entries here. To test $\lambda_{\min}(M)>\epsilon$ we attempt a Cholesky factorisation of $M-\epsilon I$. A complete factorisation costs about $p^3/3$ arithmetic operations per test. Any repair, repeat test and downstream portfolio solve also enter the total cost.

The historical evaluation in Section~\ref{sec:financial-panels} motivates counting positive-definiteness enforcement as a separate stage. For the original hard threshold and correlation floor $0.05$, the nearest-correlation implementation used a median of seven dense eigensolves in its dual objective evaluations on each panel. This count excludes the initial panel eigensolve and the separate feasibility checks. A conventional dense symmetric eigendecomposition costs order $p^3$ arithmetic operations and uses order $p^2$ storage. Different solvers and matrix representations can change these costs. Shrinking the correlation matrix towards the identity admits a scaled low-rank-plus-sparse representation with a diagonal adjustment. General nearest-correlation projection does not constrain the residual zero pattern and can introduce dense corrections. If downstream computation requires those entries, their storage or readout must be counted. The cost of enforcement depends on the repair, its target accuracy and the matrix representation required for the decision.

A request for the variance of one fixed portfolio can instead be evaluated from its portfolio-return series, without assembling a covariance. For repeated fixed-portfolio requests on the same panel, write $a_c,a_q$ for classical and quantum setup costs and $c_c,c_q$ for costs per request, in common units. When $c_q<c_c$, a quantum calculation costs less once $N_{\rm req}>(a_q-a_c)/(c_c-c_q)$ requests have arrived. For example, charge one unit per classical input read, zero classical setup, and $pT$ units for quantum setup. Even at zero quantum cost per request, more than $p/\nnz(w)$ requests of the same sparsity are needed to recover setup against separate classical scans. Caching and batching can reduce the classical cost per request.

\subsection{Numerical accuracy in the band design}\label{sec:factor-sim}

\begin{figure}[t]
\centering
\includegraphics[width=\linewidth]{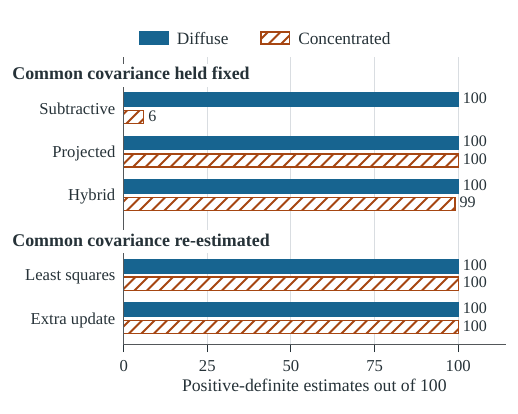}
\caption{Positive definiteness on 100 panels with pervasive factors. Each pair of rotations starts at the same projector error ($c_P=1$). The first three methods keep the common covariance fixed. The hybrid uses projected off-diagonals and the subtractive diagonal and cutoffs. The last two methods refit the loadings or take one further block update before subtraction. We count minimum eigenvalues above $10^{-8}$ after hard thresholding at $c_\tau=1$.}
\label{fig:projector-rotations}
\end{figure}

We examine two sources of numerical error. Block iteration supplies errors from an actual classical calculation. Imposed rotations let us compare different error directions at the same initial distance from the leading subspace (Figure~\ref{fig:projector-rotations}).

\noindent\textit{Errors produced by block iteration.} In the band design of Section~\ref{sec:classical}, we started each iteration from an independent Gaussian block and compared each update with the exact sample eigensystem. We recorded the first update meeting each target. The targets were maximum error $b$ in the common entries, sign-aligned coordinate error $b/\sqrt p$ together with relative eigenvalue error $b$, or projector operator error $b/\sqrt{kp}$. Here $b=0.157$ and $b/\sqrt{kp}=0.00405$. These comparisons require the exact solution and serve as retrospective diagnostics. An analyst who has only the iterates needs a prescribed update count or an observable stopping rule.

\begin{figure*}[t]
\centering
\includegraphics[width=.90\textwidth]{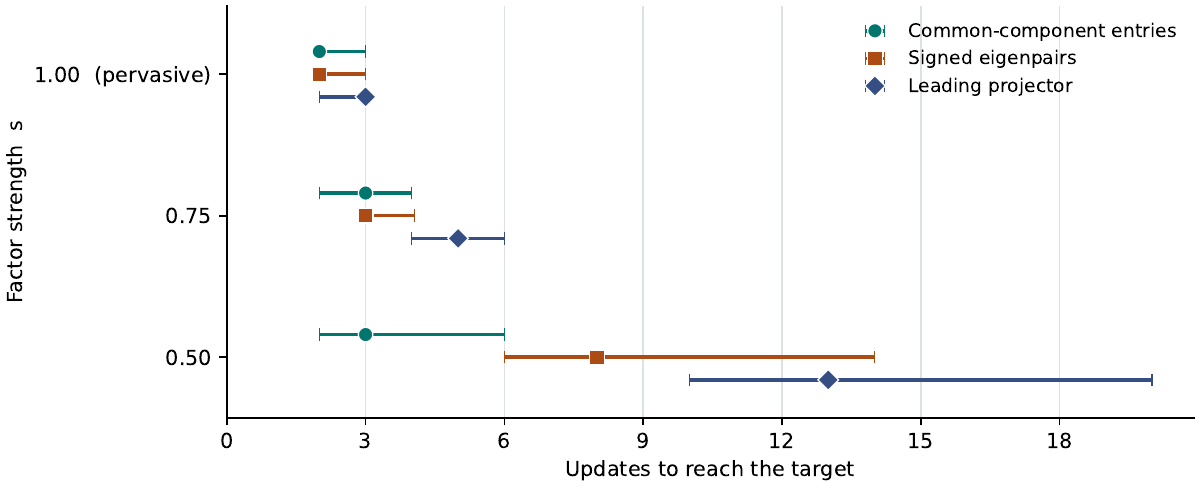}
\caption{First block update meeting each sample accuracy target, over 100 independent panels per strength in the band design. Points show medians and bars the 5th and 95th percentiles. All three strengths use the cutoffs derived for pervasive factors. Each update multiplies by $X$ and $X^\top$. Computing the exact reference is excluded from the update count.}\label{fig:factor}
\end{figure*}

At $s=1$, the median boundary eigenvalue ratio was $0.041$. The common entries and the individual eigenvectors and eigenvalues met their tolerances after two updates at the median, and the projector after three. At $s=0.5$, the ratio rose to $0.612$ and the respective counts were three, eight and thirteen (Figure~\ref{fig:factor}). At the first update meeting the entry tolerance in each weak-factor panel, the median paired increase in relative Frobenius loss relative to exact POET was $12.1\%$. At three fixed updates the increase was $14.0\%$, with 64 of the 100 panels meeting the entry tolerance and 90 estimates positive definite. Both comparisons use the same absolute tolerance derived for pervasive factors. In this design the scale of the population common entries falls as $p^{s-1}$, about $0.045$ at $s=0.5$. Meeting an absolute entry tolerance of $0.157$ thus gives little assurance about relative loss for weak factors.

At $s=1$, the refit gave 78 positive-definite estimates after one update and 100 after two. Direct compression gave 100 after three updates. These last two calculations involve comparable matrix multiplications. At $s=0.5$, refitting after three updates gave 100 positive-definite estimates, yet only 89 met the entry target and the median excess loss was $4.05\%$. Positive definiteness alone says little about the accuracy of the covariance estimate. Appendix~D.3 gives the paired comparisons at each strength.

\noindent\textit{Errors imposed at a prescribed tolerance.} An algorithmic guarantee often specifies the size of an error while leaving its direction unspecified. We therefore imposed errors on the exact sample solution and varied their pattern at a fixed norm. These controlled numerical stress tests probe sensitivity to error patterns. Empirical error models would require specifying and measuring particular quantum implementations. For coordinates we perturbed the eigenvectors, reorthonormalised and chose the step to meet the maximum-coordinate tolerance. For Gram entries we added symmetric noise scaled to meet the maximum-entry tolerance. For the projector we rotated the retained basis toward orthogonal directions spread over many series (Gaussian directions) or concentrated on $k$ randomly chosen series (directions obtained from distinct coordinate vectors). Each rotation met the prescribed operator tolerance, and we computed its compression exactly.

To choose numerical precision before considering any refit, we used two criteria, separate from the statistical calibration of the threshold in Proposition~\ref{prop:weighted-rates}. We required a median paired increase in relative Frobenius loss of at most $5\%$ over exact POET and a positive-definite estimate on all 100 pervasive panels. With Gaussian noise in the coordinates or Gram entries and diffuse rotations, the largest passing multipliers among $0.10,0.25,0.50,1$ were $c_d=0.10$, $c_G=0.25$ and $c_P=1$, respectively. On 100 independently simulated panels from the same data-generating process, all estimates were positive definite at those prespecified settings. This is a within-design check. Median loss increases were $2.35\%$, $2.76\%$ and $1.69\%$, respectively.

On each panel we also divided the maximum-entry numerical error $\maxn{\widetilde C-C_k}$ by the maximum-entry sampling error $\maxn{C_k-C_\Sigma}$, where $C_\Sigma$ is the rank-$k$ leading spectral component of the population covariance. For coordinates, diffuse rotations and Gram perturbations, the respective median ratios were $4.15\%$, $3.89\%$ and $0.54\%$ in selection, and $4.27\%$, $4.06\%$ and $0.50\%$ in validation. Retrospectively adding a median-ratio limit of $5\%$ to the original two criteria selects the same three multipliers on this grid. This ratio measures the common component. For example, the unit Gram perturbation has a median ratio of $2.15\%$ on the selection sample, yet no assembled estimate passed the positive-definiteness check. Appendix~D.3 of the supplement reports the panel counts and calculation.

With the subtractive residual, hard thresholding at $c_\tau=1$ and projector multiplier $c_P=1$, all 100 diffuse rotations gave positive-definite estimates, compared with six concentrated rotations. Both had a median root mean square error of $0.044b$ per residual entry. The largest projector-error row norm was about five times as large under concentrated rotation. In the row towards which the first eigenvector rotated, hard thresholding retained a median of $32.5$ off-diagonal entries, compared with two for exact POET. A direct comparison of the two sets gave a median of 32 changes in that row. Removing the three selected series left a positive-definite principal submatrix on every panel. Reducing $c_P$ to $0.25$ restored positive definiteness on all 100 panels. Before thresholding, the subtractive residual had three negative eigenvalues on every panel under both rotation patterns. Its indefiniteness alone therefore cannot explain the contrast.

We then held each rotated subspace and its compression fixed and changed only the residual construction. Under concentrated rotation the projected residual gave 100 positive-definite estimates. A hybrid that used its off-diagonal entries but kept the subtractive diagonal and hence the original cutoffs gave 99. Relative to exact POET, a median of $46.5$ unordered pairs changed retention status under subtraction, compared with zero under projection and two under the hybrid (Table~\ref{tab:rotation-residuals}). Counts alone do not predict definiteness. With diffuse rotations, subtraction changed a median of $62.5$ pairs, yet every estimate passed. Projection changes the finite-sample estimator and can change its diagonal. Appendix~D.3 of the supplement reports the raw residual errors and checks other threshold rules on fresh panels.

\begin{table}[t]
\caption{Concentrated rotations on 100 panels at $c_P=c_\tau=1$. We compare each thresholded residual with that of exact sample POET. The columns give the median number of unordered pairs that change retention status, the number of panels with identical support and the median paired percentage increase in relative Frobenius loss.}\label{tab:rotation-residuals}
\centering\small\setlength{\tabcolsep}{3.6pt}
\begin{tabularx}{\linewidth}{@{}Yrrr@{}}
\toprule
Method & \shortstack[r]{Changed\\pairs} & \shortstack[r]{Same support\\(panels)} & \shortstack[r]{Excess\\loss (\%)} \\
\midrule
\multicolumn{4}{@{}l}{\emph{Common covariance held fixed}} \\
Subtractive & 46.5 & 0 & 4.12 \\
Projected & 0 & 73 & 0.10 \\
Hybrid & 2 & 5 & 0.22 \\
\addlinespace[3pt]
\multicolumn{4}{@{}l}{\emph{Common covariance re-estimated}} \\
Least squares & 0 & 75 & 0.000070 \\
Extra update & 0 & 75 & 0.000072 \\
\bottomrule
\end{tabularx}
\end{table}

\noindent\textit{Changing the common covariance.} We next regressed the series on the same rotated scores. Under concentrated rotation all 100 estimates passed. The median maximum-entry change in the raw residual from exact POET fell from $1.264b$ under subtraction to $0.0032b$ after regression, compared with $0.053b$ under projection. One further block update followed by direct compression and subtraction also gave 100 passes. The two new fits span the columns of $SW$ but generally attach different covariance weights to that space (supplement, Appendix~A.1). Their median excess losses were both below $0.001\%$.

For the original fits without regression, random signs in the coordinates and Gram entries gave a largest passing multiplier of $0.05$ on a grid starting at $0.025$. Relative to unit multipliers, $c_d=0.05$ increases the Bellante coordinate precision term 400-fold at fixed $H_X$, $c_G=0.05$ increases the quantum Gram precision term 20-fold, and $c_P=0.25$ for concentrated rotations increases the base of the subspace bound fourfold. These factors describe upper bounds for the tested constructions. Refitting changes the required spectral precision. It does not by itself remove error in the covariance pilot used for subtraction.

\section{Implications for portfolio risk}\label{sec:portfolio}

\subsection{Where covariance estimation enters a portfolio decision}

Quantum portfolio methods typically begin with estimates of returns and covariances. \citet{rebentrost} combine quantum access to a covariance matrix with a portfolio linear-system solver, and \citet{qlip} develop quantum interior-point methods. Conditioning, constant factors and readout contribute substantially to the circuit costs in \citet{dalzell}. Amplitude estimation has also been applied to financial risk measures \citep{woerner}. We examine which covariance information the analyst must first recover from a panel of returns.

The size of an investment universe alone gives little indication of which computation ran on a device. The largest example in \citet{mugel} has eight assets, 53 trading steps and 1,272 binary decision variables, with a hybrid solver and a classical tensor-network comparison. \citet{acharya} run their large Russell 3000 decomposition benchmarks on classical hardware, and \citet{krompiec} simulate circuits for a market graph of roughly 250 assets. In a trapped-ion study with a 250-asset universe, \citet{cadavid} solve selected subproblems on up to 60 qubits. They compute the sample covariance, denoise correlations and form clusters classically before the device generates candidates for portfolio selection.

In the empirical application of \citet{poet}, the covariance itself is estimated afresh each month. The authors use soft thresholding on the preceding 252 daily excess returns of 100 portfolios over 2000--2010, then hold the selected portfolio for 21 trading days. Here $T>p$, whereas our comparison of spectral pilots in Section~2.4 takes $T\leq p$. The deterministic perturbation bounds still apply, while population accuracy requires a sampling result appropriate to the panel. In our simulations the specified population covariance allows us to calculate the population optimum. We take $T=252$ and $p=500$ to study the regime $T\le p$. In a rolling empirical comparison, updating the quantum input at each new window would enter the cost alongside the covariance estimate and the portfolio solve. Realised variance, turnover and exposure would measure different consequences of the resulting allocations \citep{lw17}.

\subsection{Three uses of one covariance estimate}\label{sec:three-uses}

We assess each estimate $M$ in three ways. For the whole covariance we report relative Frobenius loss, which whitens the error using $\Sigma$. For portfolio selection we invest one unit across assets with nonnegative weights (a fully invested, long-only portfolio). Write $\mathcal W_+=\{w\geq0:\one^\top w=1\}$, let $w_\star$ minimise $w^\top\Sigma w$ on $\mathcal W_+$, and define
\[
\begin{split}
 \widehat w(M)&\in\arg\min_{w\in\mathcal W_+} w^\top M w,\\
 \text{variance ratio}(M)&=
 \frac{\widehat w(M)^\top\Sigma\widehat w(M)}
      {w_\star^\top\Sigma w_\star}.
\end{split}
\]
A ratio of one attains the lowest feasible population variance. For variance forecasting, the weights are fixed in advance. Each spread holds half a unit long in asset $i$ and half a unit short in asset $i+1$, so its variance depends on the covariance between neighbours. We report absolute relative error for this scalar.

\begin{table*}[t]
\caption{Three uses of a covariance estimate on the same 100 pervasive-factor panels ($p=500$, $T=252$, $s=1$). POET uses $c_\tau=1$. The entries are panel medians. For spreads we first take the median absolute relative variance error across the 499 adjacent pairs within each panel. Smaller values are better in all columns. Equal weights give an allocation only.}\label{tab:decisions}
\centering\small
\begin{tabular}{@{}lrrr@{}}
\toprule
Estimator & Relative Frobenius loss & Long-only variance ratio & Spread error (\%) \\
\midrule
Exact POET & 0.353 & 1.084 & 6.10 \\
Diagonal residual & 0.687 & 1.016 & 13.59 \\
Sample covariance & 1.413 & 2.510 & 5.94 \\
Linear shrinkage & 1.378 & 1.809 & 5.89 \\
Nonlinear shrinkage & 0.655 & 1.030 & 13.05 \\
Equal weights & --- & 1.803 & --- \\
\bottomrule\end{tabular}
\end{table*}

For the whole covariance, exact POET has the smallest median loss in Table~\ref{tab:decisions}. It and the diagonal-residual estimator use the same sample common component $C_k$. At $c_\tau=1$, POET retains residual correlations whose magnitude reaches the threshold (approximately $0.202$), while the diagonal-residual estimator retains only the residual variances. The linear and nonlinear shrinkage estimates retain the sample eigenvectors and shrink their eigenvalues by different rules \citep{lw04,lw20}. For portfolio selection, the diagonal-residual estimate gives lower population variance than POET on every panel, with a median reduction of $6.07\%$ (95\% Monte Carlo interval $5.83\%$ to $6.27\%$). We compute the percentage change within each panel before taking its median. The interval uses order statistics across independent simulated panels to quantify uncertainty about that median.

The population weights help explain this reversal. Let $w_{\rm diag}$ be the long-only optimum computed with the true common covariance and residual variances after setting all residual correlations to zero. The fraction of capital moved is $\tfrac12\norm{w_{\rm diag}-w_\star}_1$. In the homogeneous band, every residual has variance one, and neighbouring residuals have the same correlation. In every simulated pervasive-factor panel of this design, all 500 population-optimal weights were positive. At this interior optimum the first-order condition is $\Sigma w_\star\propto\one$. For any fully invested $w$, the cross term in the variance difference vanishes because $\one^\top(w-w_\star)=0$, leaving
\begin{equation}\label{eq:excess}
 w^\top\Sigma w-w_\star^\top\Sigma w_\star
 =(w-w_\star)^\top\Sigma(w-w_\star).
\end{equation}
Dropping the population residual correlations moves little capital and raises variance by only $0.08\%$ at the median (Table~\ref{tab:design-reversal}). There is correspondingly little variance to recover by estimating those correlations from 252 observations. The sample estimates favour the diagonal rule even when short sales are allowed, although constraints can regularise estimated weights in other settings \citep{jagannathanma}.

The second design keeps the same factor structure but divides the residuals into 250 independent pairs. Within each pair the variances are one and two, and the correlation is $0.8$. Ignoring these correlations now changes the optimal allocation substantially. Some nonnegativity constraints bind and the cross term can be nonzero, so the identity~\eqref{eq:excess} for an interior optimum need no longer hold. We evaluate both portfolios under the full $\Sigma$. For the sample comparison we use $c_\tau=1.5$ in both designs, since at $c_\tau=1$ none of the paired-design POET estimates passes the positive-definiteness test. At $1.5$ every estimate passes and the ordering reverses across designs. In the band design the population neighbour correlation is $0.298$, between the two nominal cutoffs $0.202$ and $0.303$. Retention depends on the estimated residual correlations. The value of estimating residual correlations for portfolio allocation depends jointly on their influence on the optimal weights and the statistical accuracy with which they can be estimated.

\begin{table*}[t]
\caption{Effect of residual correlations on long-only allocation. Each row gives medians over 100 pervasive-factor panels. The population columns compare the weights chosen with and without the true residual correlations. The sample columns evaluate estimated weights under the full population covariance, relative to its optimum. The POET comparison uses $c_\tau=1.5$ in both designs.}\label{tab:design-reversal}
\centering\small
\begin{tabular}{@{}lrrrr@{}}
\toprule
 & \multicolumn{2}{c}{Population, correlations omitted} & \multicolumn{2}{c}{Variance ratio, estimated weights}\\
\cmidrule(lr){2-3}\cmidrule(l){4-5}
Residual design & Capital moved (\%) & Excess variance (\%) & Exact POET & Diagonal residual\\
\midrule
Homogeneous band & 1.42 & 0.08 & 1.061 & 1.016\\
Heterogeneous pairs & 32.29 & 16.34 & 1.019 & 1.184\\
\bottomrule
\end{tabular}
\end{table*}

For forecasting spread variances, the sample covariance and linear shrinkage gave nearly identical errors in the homogeneous band. POET exceeded the direct sample forecast by a median of $0.157$ percentage points in paired comparisons (95\% interval $0.133$ to $0.179$). For scale, a single Gaussian spread with $T=252$ has a median absolute relative sample-variance error of $6.02\%$. The nonlinear shrinkage rule gives more accurate allocations than linear shrinkage here, yet its median spread error is $13.05\%$. A user interested only in the $p-1$ adjacent spreads can compute their sample variances directly from returns in $O(Tp)$ operations.

\subsection{Numerical accuracy and the selected portfolio}

For the portfolio comparisons we use direct compression and subtraction throughout, without refitting the loadings. After three block updates all 100 pervasive-factor estimates pass the test $\lambda_{\min}(M)>10^{-8}$, and their median long-only variance ratio agrees with exact POET's to three decimal places. In the weak-factor design ($s=0.5$), 90 of 100 estimates pass. For these 90 the median paired increase in population variance relative to exact POET is $2.10\%$ (95\% Monte Carlo interval $1.44\%$ to $2.40\%$). This comparison uses the exact \emph{sample} POET portfolio as its reference. The variance ratios in Tables~\ref{tab:decisions} and~\ref{tab:design-reversal} use the population optimum.

An adaptive rule also returns weights for panels that fail the first test. Starting at three updates, it checks the estimate after each further update, up to six, then uses equal weights if the estimate still fails. All ten initial failures at $s=0.5$ passed at update four. Over all 100 weak-factor panels the rule used 3.10 updates on average and gave a median paired variance increase of $2.17\%$ relative to exact POET (95\% Monte Carlo interval $1.46\%$ to $2.53\%$). Six fixed updates on every panel gave a median variance ratio of $1.087$, against $1.084$ for exact POET. Each additional positive-definiteness test counts towards the adaptive rule's cost. Equal weighting alone \citep{demiguel} has a median variance ratio of $1.80$ in the pervasive design and $1.04$ in the weakest design.

\subsection{What entrywise covariance bounds guarantee}

The maximum-entry error from Section~\ref{sec:budget} also gives a bound on the variance of a selected portfolio. Its usefulness depends on the scale of the optimum. Suppose every portfolio in a feasible set $\mathcal W$ has gross exposure $\norm w_1\leq G$, the sum of its absolute asset weights. If $\epsilon_M=\maxn{M-\Sigma}$, then
\begin{equation}\label{eq:gross}
 |w^\top(M-\Sigma)w|\leq G^2\epsilon_M.
\end{equation}
Let $\widehat w$ and $w_\star$ minimise estimated and population variance over this same set, assuming both minima are attained. Each objective can differ from its estimated value by at most $G^2\epsilon_M$ at either portfolio. Applying~\eqref{eq:gross} twice, together with estimated optimality, gives
\begin{equation}\label{eq:constrained}
 0\leq \widehat w^\top\Sigma\widehat w-w_\star^\top\Sigma w_\star
 \leq 2G^2\epsilon_M .
\end{equation}
For fully invested long-only weights, $G=1$. Applied to $S$ in the pervasive design, the median of this distribution-free upper bound \citep{gross}, divided by the population-optimal variance, was $648$. The observed median excess variance on that scale was $2.510-1=1.510$. Here the median optimal variance was only $0.00319$. Diversification across assets with loadings of both signs makes this optimum small relative to the worst error permitted by the bound.

For the thresholded estimate, Proposition~\ref{prop:residual}(c) gives $\epsilon_M\leq\maxn{\widehat\Sigma_{\rm pilot}-\Sigma}+t_+$. The right-hand side is smallest at zero threshold, where the estimate equals the covariance pilot. It thus gives no basis for ranking regularisation choices. On the same panels, raising $c_\tau$ from $1$ to $1.5$ increased exact POET's median relative Frobenius loss from $0.353$ to $0.484$ while reducing its median long-only variance ratio from $1.084$ to $1.061$.

Equation~\eqref{eq:constrained} assumes a global minimum of estimated variance. The sample covariance is positive semidefinite because it is a Gram matrix. It can be singular when $p\geq T$, while its quadratic objective remains convex on the long-only simplex. A strictly positive-definite estimate gives a strictly convex objective and supports inverse-based formulas. An indefinite estimate still admits a global minimum on the compact simplex, but the positive-semidefinite argument for convexity no longer applies. In the historical study the constrained solver accepts the singular sample Gram matrix and applies a strict feasibility check to thresholded estimates before using them in the same solver. An unrepaired thresholded estimate that fails the check triggers the specified equal-weight fallback. A feasible solution within $\zeta$ of the global estimated minimum adds at most $\zeta$ to the bound. Appendix~D gives the solver checks \citep{habibniakazemzadeh2026supplement}.

With unrestricted short sales and a positive-definite estimate $M$, the budget-constrained minimum-variance weights have the closed form
\begin{equation}\label{eq:gmv}
 w(M)=\frac{M^{-1}\one}{\one^\top M^{-1}\one}.
\end{equation}
Recovering individual weights therefore needs the signed coordinates of $M^{-1}\one$ and their sum. Theorem~2.1 of \citet{elliptical} and Proposition~\ref{prop:weighted-rates} control the full inverse in operator norm under their respective conditions. Proposition~\ref{prop:residual}(b) supplies a residual-inverse bound under the threshold margin. A variance-ratio guarantee for the weights requires control of both the numerator and the normalising denominator in~\eqref{eq:gmv}. \citet{ding} establish such risk consistency for their own factor estimator and exposure-constrained allocation. Supplement Section~D.4 gives two examples of how conditioning and portfolio variance can respond differently to shrinkage. For a prespecified portfolio there is no optimisation or inverse to compute (Section~\ref{sec:scalar}).

\subsection{Dependence and the information in a return panel}\label{sec:depend}

Independently sampling row indices, as in Section~\ref{sec:scalar}, controls numerical error in computing an average of the observed returns. Repeated access to a panel leaves its sampling uncertainty unchanged. The original POET analysis allows stationary, strongly mixing observations. The elliptical analysis behind~\eqref{eq:poet-pilots} treats independent, identically distributed observations (Table~\ref{tab:assumptions}).

For example, let $Y_t=(w^\top(r_t-\mu))^2$ for fixed weights $w$ and population mean $\mu$. If the returns have a finite fourth moment and their squares satisfy a central limit theorem with summable autocovariances, the asymptotic standard error of the sample mean of $Y_t$ is
\[
 \left\{\frac{1}{T}\sum_{h=-\infty}^{\infty}\operatorname{Cov}(Y_t,Y_{t+h})\right\}^{1/2}.
\]
Serial dependence enters through the lagged covariances. The empirical kurtosis in~\eqref{eq:kurt} instead determines numerical precision when accessing the fixed panel. Predicting a time-varying covariance requires a model or estimation window suited to that variation. Evaluating a portfolio whose weights were learned on the same returns also requires a separate generalisation argument or out-of-sample evaluation.

\subsection{An empirical study of thresholding feasibility}\label{sec:financial-panels}

We use daily returns from the Kenneth French Data Library \citep{frenchlibrary} to examine whether a thresholded covariance estimate is usable in the portfolio problem. The observations are returns on characteristic-sorted research portfolios. The main panels contain 375 US series and 500 series that include 125 international portfolios. Portfolios can share underlying securities, which can create collinearity and residual dependence. Validation on individual securities would require a separate study.

For each of 312 monthly rebalances from January 2000 through December 2025, we estimate the common component using the leading three sample eigenpairs of the previous 252 daily returns. We evaluate long-only, fully invested weights after the first trading day's close and allow holdings to drift until the next rebalance. Here we use the exact sample eigenpairs, so subtraction and projection give the same residual covariance $R$ before thresholding. We retain its diagonal and compare hard thresholding with soft thresholding at multipliers $0.5$, $1$, $1.5$, $2$, and $3$ in~\eqref{eq:poet}. For the thresholded estimates we require that the minimum eigenvalue exceed $10^{-8}$ after scaling the average sample variance to one. The unrepaired thresholding strategies use equal weights whenever the check fails. The sample covariance enters the convex portfolio problem in its positive-semidefinite form, including when it is singular.

After observing failures of the original rule, we compared two ways to raise the smallest eigenvalue of the estimated correlation matrix to a specified floor. The first shrinks the correlation matrix towards the identity (DB, for diagonal blending) \citep[Section~5.3]{higham2016shrink}. The second projects it onto the set of correlation matrices satisfying the floor, using Frobenius distance (CP) \citep{higham2002nearest,qisun2006}. Both repairs preserve estimated variances and act on the assembled matrix after thresholding. They address a different problem from the choice of residual in Section~\ref{sec:factor-sim}. We use floors $0.001$, $0.01$, $0.05$, and $0.10$.

\begin{figure}[t]
\centering
\includegraphics[width=\linewidth]{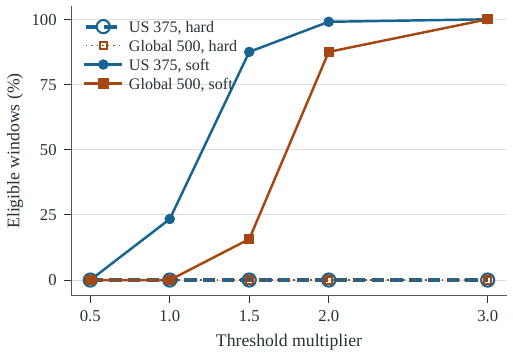}
\caption{Proportion of assembled estimates passing the eigenvalue test before repair. Each point is the percentage of 312 monthly windows with scaled minimum eigenvalue above $10^{-8}$, using 252 training days and three factors. The two hard-threshold curves coincide at zero for every tested multiplier.}
\label{fig:threshold-eligibility}
\end{figure}

Figure~\ref{fig:threshold-eligibility} shows that hard thresholding failed the eigenvalue test in every window at every tested multiplier. Soft thresholding at multiplier two passed in 309 of 312 US windows and 273 of 312 global windows. At multiplier three it passed in all 312 windows of each panel. At this multiplier both rules retained the same median share of off-diagonal residual pairs, 0.15\% in US 375 and 0.79\% in Global 500. At a common cutoff the two rules select the same pairs except for ties. Soft thresholding also reduces the magnitude of each retained covariance. The retained share alone therefore gives little guidance about positive definiteness.

Composition also mattered. At hard multiplier one, all 25 mixed-family US panels failed throughout. At dimension 100, the size--investment and size--operating-profitability controls passed in 107 and 52 months, respectively. All 12 mixed-family draws of that dimension failed in every month. These draws share series and dates.

Both repairs attained all tested floors. In each window we divided the Frobenius distance between the original and repaired correlation matrices by the Frobenius norm of the original. At hard multiplier one and floor $0.05$, the median of this ratio was 24.52\% for shrinkage towards the identity and 0.78\% for nearest-correlation repair in US 375. The corresponding changes in Global 500 were 41.10\% and 1.26\%. These distances measure how much the repair alters the estimate. The population correlation matrix is unobserved.

Table~\ref{tab:historical-risk} gives gross annualised volatility and turnover. The volatility differences in percentage points (nearest-correlation projection minus shrinkage towards the identity) were $-0.195$ ($[-0.331, -0.054]$) in Global 500 and $-0.032$ ($[-0.129, 0.069]$) in US 375. Compared with the sample covariance, nearest-correlation repair gave higher volatility in both panels, $+0.033$ ($[0.007, 0.058]$) in Global 500 and $+0.060$ ($[0.021, 0.101]$) in US 375. Relative to linear shrinkage, the differences were $+0.006$ ($[-0.054, 0.061]$) and $+0.050$ ($[0.005, 0.098]$), respectively.

The $95\%$ percentile intervals use paired resampling of three-month blocks of fitted strategy returns. They are exploratory and unadjusted for multiple comparisons. Returns exclude transaction costs. Supplement Section~D.5 gives the six-month intervals, the sensitivity to the correlation floor and the turnover comparisons. All historical calculations are classical.

\begin{table}[t]
\caption{Annualised gross realised volatility and mean monthly one-way turnover (percent). Both repairs use hard thresholding at multiplier one and floor $0.05$. DB denotes shrinkage towards the identity and CP denotes nearest-correlation projection.}\label{tab:historical-risk}
\centering\small\setlength{\tabcolsep}{3pt}
\begin{tabularx}{\linewidth}{@{}Yrrrr@{}}
\toprule
 & \multicolumn{2}{c}{US 375} & \multicolumn{2}{c}{Global 500} \\
\cmidrule(lr){2-3}\cmidrule(l){4-5}
Strategy & Volatility & Turnover & Volatility & Turnover \\
\midrule
Sample covariance & 15.20 & 19.00 & 9.29 & 17.45 \\
Linear shrinkage & 15.21 & 17.76 & 9.32 & 16.65 \\
Diagonal residuals & 15.36 & 16.98 & 9.76 & 14.62 \\
Hard 1, DB & 15.29 & 15.91 & 9.52 & 14.22 \\
Hard 1, CP & 15.26 & 18.99 & 9.32 & 17.94 \\
Soft 3, unrepaired & 15.35 & 16.87 & 9.67 & 14.83 \\
\bottomrule
\end{tabularx}
\end{table}

\section{Research agenda and concluding assessment}\label{sec:agenda}

\subsection{Open problems}

Proposition~\ref{prop:weighted-rates} gives rates for the inverse and relative Frobenius loss when the reconstructed common covariance has the correct fixed rank and is real, positive semidefinite and accurate entry by entry. The result also assumes pervasive factors, entrywise sampling accuracy and an operator-norm bound for the estimated residual. Extending the result to weaker factors or growing rank calls for separate analysis. For dependent panels, the entrywise covariance-pilot bound and residual calibration require a model for that dependence. A row-wise guarantee for a quantum subspace routine would address the concentration of error seen in Section~\ref{sec:factor-sim}. The same experiments motivate a finite-sample alternative to the sufficient threshold margin, which failed on every panel at the default threshold.

A computational question is how to identify and estimate the large residual entries without examining every pair. Correlation thresholding needs residual variances. Product-variance thresholding also needs residual observations or equivalent estimates of their fourth moments. The cost of finding the retained entries belongs in a comparison of sparse outputs. For a fixed variance or regularised inverse action, a different question is how often a prepared panel can be reused before it changes. Classical cached calculations and iterative solves can also exploit that reuse. \citet{yuan}, for example, obtain principal-subspace scores from prepared quantum feature states. For classical observations one would need to count preparing that state, reading the scores and refreshing the data. For dependent observations, Section~\ref{sec:depend} identifies the additional sampling argument needed to relate a computed quantity to the population target.

\subsection{Concluding assessment}

For the \emph{variance of one fixed portfolio}, coherent algorithms depend on the state overlap or on the variability and range of squared returns. The direct classical comparator is a scan costing $O(T\,\nnz(w))$. The number of requests made before the data change determines how much input preparation can be shared.

For \emph{individual principal directions}, tighter coordinate accuracy can increase the cost of reading numerical vectors much faster than it increases the number of classical block updates. For the \emph{common covariance}, a basis and its compression suffice. With access to the observations, the analyst can also refit the loadings. When the leading eigenvalues dominate, regression permits a coarser basis, which can reduce both quantum readout requirements and the number of classical iterations. The refit itself takes work comparable to a block update. A comparison based on spectral precision alone misses both effects.

For the \emph{regularised covariance}, forming residual entries dominates the spectral step in the direct all-pairs calculation when there are few factors relative to the number of variables. After preprocessing, approximate quantum multiplication has a generic bound of order $\widetilde O(p^2\sqrt{T/\log p})$ at entrywise tolerance $b$ for standardised data. Approximate and fast exact classical products provide other baselines. Writing a dense matrix already takes order $p^2$ operations. A sparse representation changes that requirement if the retained entries can be located efficiently.

With approximate factors, projecting out the factors and refitting the loadings both improved positive definiteness in the concentrated-rotation experiment. The refit preserves the sample variances, whereas projection can change them. Even with exact sample factors, retaining the same pairs need not give the same outcome. In both historical panels at multiplier three, every soft-thresholded estimate passed the eigenvalue test and every hard-thresholded estimate failed it. When the decision requires positive definiteness, the test and any repair enter its cost.

The available bounds leave open whether quantum computation can reduce the total cost of estimating a regularised factor covariance from classical observations. Example~\ref{ex:three} illustrates why the answer depends on the intended use. For the equal-weight position in the second and third series we can estimate variance directly from their average return. Choosing the position requires learning which covariances affect the allocation. These two tasks call for different outputs, different accuracies and different computational comparisons.

\begin{acks}[Acknowledgments]
Ali Habibnia is the corresponding author.
\end{acks}

\begin{funding}
This work received no specific funding.
\end{funding}

\begin{supplement}
\stitle{Technical supplement and reproduction files}
\sdescription{Proofs, resource calculations, simulation diagnostics, conditioning examples, the historical portfolio study, code, and generated tables and figures.}
\end{supplement}

\section*{Data and code availability}
The replication package is available in the \href{https://github.com/AliHabibnia/quantum-algorithms-for-covariance-estimation}{\mbox{GitHub repository}}. It includes simulation code and results and scripts for generating figures and tables. The package also contains archived estimates and paired comparisons from the historical portfolio study, with daily strategy returns for selected specifications. The source returns were obtained from the Kenneth French Data Library \citep{frenchlibrary}. The data manifest identifies the original vintages by source URL, release header, and SHA-256 checksum. Re-estimation requires these vintages.

\section*{Statement on AI use}
OpenAI ChatGPT and Anthropic Claude assisted with code, literature searches, and language editing. AI assistance with code included help with the scripts used to generate the figures. The authors also received editorial feedback from the Virginia Tech language-model service. The authors designed, verified, and interpreted all analyses and take full responsibility for the content.

\bibliographystyle{spr-ims-nameyear}
\bibliography{statistical_science_references}
\end{document}